%% file: frontMatter.tex
\documentclass[preprint,12pt,3p,authoryear]{elsarticle}

\usepackage{amsfonts}
\usepackage{dsfont}
\usepackage{amssymb}
\usepackage{amsmath}
\usepackage{bbm}
\usepackage{graphicx}
\usepackage{subcaption}

\usepackage[retainorgcmds]{IEEEtrantools}

\usepackage[colorlinks]{hyperref}
\hypersetup{
  citecolor = {blue}
}

\usepackage{siunitx}
\usepackage{pdflscape}

\usepackage{enumitem}

\usepackage[normalem]{ulem}
\useunder{\uline}{\ul}{}

\usepackage{setspace}
\usepackage[utf8]{inputenc}

\usepackage[ruled,vlined,linesnumbered]{algorithm2e}

\usepackage{nicefrac}
\usepackage{xspace}
\usepackage{float}
\usepackage{caption}
\usepackage{subcaption}

\usepackage{
  rotating,
  lscape,
  longtable,
  tabu,
  booktabs,
  multirow,
  array
}

\usepackage[capitalise,noabbrev]{cleveref}
\usepackage{verbatim}
\usepackage{mathtools}
\usepackage{tabularx}

\usepackage{tikz}
\usepackage{tkz-graph}

\usetikzlibrary{
  arrows,
  arrows.meta,
  shapes,
  shapes.geometric,
  positioning,
  calc,
  decorations.pathmorphing,
  decorations.markings,
  decorations.pathreplacing
}

\let\svtikzpicture\tikzpicture
\def\tikzpicture{\noindent\svtikzpicture}

\newcommand{\uset}[1]{\ifmmode\left\{\,#1\,\right\}\else\{\,#1\,\}\fi}
\newcommand{\ulst}[1]{\ifmmode\left[\,#1\,\right]\else[\,#1\,]\fi}
\newcommand{\upar}[1]{\ifmmode\left(\,#1\,\right)\else(\,#1\,)\fi}
\newcommand{\uioc}[1]{\ifmmode\left(\,#1\,\right]\else(\,#1\,]\fi}
\newcommand{\uico}[1]{\ifmmode\left[\,#1\,\right)\else[\,#1\,)\fi}

\newtheorem{proposition}{Proposition}

\newenvironment{proof}
{\noindent\textbf{Proof}.}
{\hfill$\square$}

\newtheorem{definition}{Definition}

\newtheorem{remark}{Remark}
\newtheorem{assumption}{Assumption}

\journal{Transportation Research Part C: Emerging Technologies}
\begin{document}

\begin{frontmatter}

\title{Policy Map for Vehicle Rebalancing with Incentives Under Adherence Uncertainty}

\author[aff1]{Avalpreet Singh Brar\corref{cor1}}
\ead{brar0002@e.ntu.edu.sg}

\author[aff1]{Rong Su}
\ead{rsu@ntu.edu.sg}

\author[aff2]{Christos G. Cassandras}
\ead{cgc@bu.edu}

\author[aff3]{Max Ng}
\ead{manng.tsz@gmail.com}

\author[aff4]{Yi Zhang}
\ead{yzhang120@e.ntu.edu.sg}

\author[aff5]{Xinling Li}
\ead{xinli831@mit.edu}

\author[aff6]{Yuling Li}
\ead{yuling@ustb.edu.cn}

\author[aff7,aff8]{Kun Zhang}
\ead{zhangkun22@buaa.edu.cn}

\author[aff5]{Gioele Zardini}
\ead{gzardini@mit.edu}

\cortext[cor1]{Corresponding author}

\eadsep

\address[aff1]{School of Electrical and Electronic Engineering, Nanyang Technological University, Singapore}

\address[aff2]{Division of Systems Engineering, Boston University, USA}

\address[aff3]{Uber Technologies, Inc., San Francisco, CA, USA}

\address[aff4]{Agency for Science, Technology and Research, Singapore}

\address[aff5]{Laboratory for Information and Decision Systems, Massachusetts Institute of Technology, USA}

\address[aff6]{School of Automation and Electrical Engineering, University of Science and Technology Beijing, China}

\address[aff7]{School of Astronautics, Beihang University Beijing, China}

\address[aff8] {State Key Laboratory of High-Efficiency Reusable Aerospace Transportation Technology, Beijing, China}

\tnotetext[t1]{This research is supported by the National Research Foundation, Singapore through its Medium Sized Center for Advanced Robotics Technology Innovation (CARTIN) under Project WP2.7. Kun Zhang's research is supported by the National Foreign Experts Program of China, and the Beijing Nova Program.}

\begin{abstract}
Ride-hailing platforms influence idle driver repositioning
through recommendations, monetary incentives, and surge pricing,
but the relative value of these interventions remains unclear
under uncertain and heterogeneous driver adherence.
Moreover, the most effective intervention depends on local supply and demand conditions,
so a single city-wide policy can be outperformed by deploying different interventions in different regions.
We formulate an adherence-aware policy selection problem
that jointly determines the policy deployed in each region
and the intervention offered to each driver.
However, solving it exactly is intractable in real time for large fleets.
We therefore develop \emph{Policy Map}, a scalable algorithm
that decomposes the problem into regional decisions
by tagging each idle driver to a reachable region
and selects the policy in each region
using analytical conditions for policy dominance, equivalence, and switching.
Simulations using New York City taxi data show
that Policy Map attains platform profit within \(5\%\) of centralized optimization
while computing its decisions more than \(10^3\) times faster.
Relative to state-of-the-art vehicle rebalancing
and joint rebalancing and surge pricing models,
Policy Map improves
platform profit by \(9.22\%\),
driver profit by \(9.38\%\),
and allocation rate by \(8.50\%\),
while reducing passenger waiting time by \(14.35\%\) on average.
\end{abstract}

\begin{keyword}
vehicle rebalancing \sep surge pricing \sep incentive \sep human factors
\end{keyword}

\end{frontmatter}


\input{mainText}

\bibliographystyle{elsarticle-harv}

\bibliography{bibsample}

\appendix
\input{appendix}

\end{document}

%% file: mainText.tex
\section{Introduction}

Mobility-on-demand platforms must continuously match stochastic passenger demand with spatially distributed vehicle supply. Persistent spatiotemporal imbalances create local shortages and surpluses, which increase passenger waiting times and empty vehicle travel and reduce driver earnings~\citep{zardini2022analysis,xinling26}. Ride-hailing platforms commonly address these imbalances through repositioning recommendations to idle drivers, cashback offers, or surge pricing in high-demand regions.

Unlike autonomous fleets, human drivers are free to ignore the platform's recommendations, and we refer to the likelihood that a driver repositions to the recommended region as the driver's \emph{adherence}. Drivers differ in their destination preferences, their confidence in the recommender system, and their responses to cashback and surge, so the realized supply is uncertain. Cashback and surge also carry different costs: cashback is paid directly by the platform, whereas surge attracts drivers but suppresses passenger demand. The most effective choice therefore depends on how drivers respond and on local supply--demand conditions, and it can differ across regions at the same time. Although rebalancing, pricing, and incentives have each been studied extensively, platforms lack a principled way to choose among them under heterogeneous driver adherence.

This paper addresses this gap with an adherence-aware framework in which the platform selects a \emph{policy} for each region, namely recommendation only, recommendation with cashback, or recommendation with surge, and decides the \emph{intervention} for each idle driver under that policy, namely the recommendation and, where applicable, the cashback offer or surge level communicated to the driver. Driver repositioning depends on dynamically evolving confidence in the recommender system, individual destination preferences, prevailing supply--demand conditions, and the extent to which each incentive increases their probability of repositioning to the recommended region. The resulting joint problem is a mixed-integer nonconvex program that is computationally intractable in real time for large fleets; we therefore develop \emph{Policy Map}, a scalable algorithm that uses analytical conditions for policy dominance, equivalence, and switching to select regional policies.

\subsection{Literature Review}

We review three streams of literature. The first studies vehicle rebalancing through repositioning recommendations, the second combines rebalancing with surge pricing and cashback incentives, and the third examines the uncertainty in driver adherence that arises from human factors such as preferences and confidence in the recommender system.

\subsubsection{Vehicle Rebalancing}
Vehicle rebalancing has been widely studied to mitigate spatial supply--demand imbalances in shared mobility systems. Early work used fluid network models~\citep{pavone2012robotic} and queueing networks~\citep{zhang2016control}, followed by receding-horizon control with predicted demand~\citep{miao2015taxi} and model-free reinforcement learning~\citep{wen2017rebalancing}. Subsequent work incorporated uncertainty and richer operational constraints, integrating rebalancing with ride-sharing~\citep{wallar2018vehicle}, stochastic and data-driven model predictive control~\citep{tsao2018stochastic,iglesias2018data}, service fairness~\citep{brar2020ensuring}, adaptive selection of the rebalancing frequency and prediction horizon~\citep{brar2021dynamic}, charging and scheduling of electric fleets~\citep{brar2022supply}, and driver--customer matching under demand uncertainty~\citep{guo2021robust}. Learning-based approaches have targeted large-scale fleet control: \citet{gammelli2021graph} combined graph neural networks with reinforcement learning, \citet{qian2022drop} developed hierarchical deep reinforcement learning for ride-hailing repositioning, and \citet{jusup2026scalable} used constrained mean-field reinforcement learning with service-accessibility guarantees. Other work has broadened how repositioning is represented, through individualized relocation guidance based on path-oriented revenue forecasts~\citep{beojone2023relocation}, distributed coverage control of idle vehicles~\citep{zhu2024coverage}, and predictive path planning on the road network to minimize expected passenger-allocation time~\citep{brar2025wise}. Most recently, rebalancing has been integrated with RoboTaxi routing~\citep{li2026integrated}, causal demand effects in deep reinforcement learning~\citep{cao2026causal}, and decision-focused prediction~\citep{guo2026smart}.

\subsubsection{Vehicle Rebalancing with Pricing and Incentives}
Platforms can also regulate supply--demand imbalances through pricing and incentives that influence rider and driver behavior. \citet{bimpikis2019spatial} characterized spatial pricing when drivers endogenously choose where to operate, \citet{guda2019your} studied the combined use of surge pricing, demand forecasts, and worker incentives to influence strategic driver relocation, and \citet{sadeghi2019re} rebalanced self-interested ride-sourcing drivers by sharing driver locations and paying drivers to relocate. Pricing has also been integrated with fleet management. \citet{LEI202060} jointly optimized dynamic pricing and vehicle allocation for fully compliant drivers, \citet{turan2020dynamic} coupled pricing with routing for non-electric and electric autonomous mobility-on-demand (AMoD) fleets, including charging decisions for the latter, and \citet{wollenstein2020joint} jointly optimized spatial pricing and vehicle rebalancing. For human-driven fleets, incentives have been designed to induce repositioning using mean-field multi-agent reinforcement learning~\citep{shou2020reward}, mean-field Markov decision processes for spatial--temporal subsidies~\citep{zhu2021mean}, and location-based incentives deployed under platform budget constraints~\citep{ong2021driver}. Richer pricing formulations include spatial--temporal pricing via reinforcement learning~\citep{chen2021spatial}, approximation methods for shared-vehicle systems~\citep{banerjee2022pricing}, pricing with user matching in round-trip car-sharing~\citep{brar2024integrated}, network models with congestion and driver relocation~\citep{afifah2022spatial}, and scalable reinforcement learning for ride-hailing pricing~\citep{lei2023scalable}. \citet{hu2024optimal} examined how surge pricing, driver bonuses, and information sharing influence strategic driver relocation in a two-region market, and \citet{lai2023spatiotemporal} jointly optimized spatiotemporal pricing, fleet management, and fleet sizing for AMoD systems. Surge pricing has also been studied as a remedy for inefficient long-distance pickups~\citep{castillo2017surge}, through driver-side payment design~\citep{garg2022driver}, and through incentive-compatible spatiotemporal prices~\citep{ma2022spatio}. Recently, \citet{li2025learning} formulated joint rebalancing and dynamic pricing as a reinforcement-learning problem, showing the complementary roles of demand modulation and supply redistribution.

\subsubsection{Human Factors in Vehicle Rebalancing}
Recent rebalancing research has begun to explicitly account for driver adherence, recognizing that platforms can recommend but not enforce repositioning and that drivers adopt their own relocation strategies~\citep{ashkrof2024relocation}. \citet{haferkamp2024heatmap} developed driver-specific opportunity heatmaps for decentralized repositioning and examined how drivers' willingness to follow them affects system performance. \citet{chen2024rebalance} incorporated driver preferences and recommendation acceptance into personalized repositioning, \citet{zhou2024preference} balanced driver preferences against fleet-level coordination, and \citet{lindstroem2025taxi} quantified the effect of probabilistic compliance on repositioning performance. \citet{brar2026vehicle} modeled adherence through evolving confidence and destination preferences, and generated simultaneous fleet-wide recommendations.

\paragraph{Research Gap}
Despite this progress, existing work offers limited guidance on how platforms should select among alternative policies when driver responses are uncertain and heterogeneous. The choice between recommendations, monetary incentives, and surge pricing depends on whether the additional driver response justifies the cost of a policy, given regional supply and demand, rebalancing costs, and passenger sensitivity to surge pricing. To the best of our knowledge, selecting among recommendation, cashback, and surge policies for each region of a general multi-region network, jointly with the intervention for each driver under uncertain, heterogeneous, and dynamically evolving adherence, remains an open problem.

\subsection{Statement of Contribution}

The main contributions of this paper are threefold.

\begin{enumerate}

\item We formulate an adherence-aware policy selection problem that jointly determines the policy deployed in each region (recommendation-only rebalancing, recommendations with cashback, or recommendations with surge) and the intervention offered to each driver under uncertain and heterogeneous adherence. We refer to this formulation as the \emph{Centralized Model}.

\item We develop \emph{Policy Map}, a scalable algorithm that solves this problem within real-time computational limits. Policy Map tags each idle driver to a reachable region, computes the decisions of each region in closed form, and selects the policy in each region using analytical conditions for policy dominance, equivalence, and switching, allowing different policies to be deployed across the city without solving the mixed-integer nonconvex Centralized Model at every decision period.

\item We evaluate Policy Map using New York City taxi data. Against the Centralized Model, it recovers most of the performance while computing its decisions more than \(10^3\) times faster. At full scale, it outperforms state-of-the-art vehicle rebalancing and joint rebalancing and surge pricing models, and sensitivity analyses show that these improvements hold across a broad range of behavioral and distributional assumptions and when driver preferences, responses, and adherence are estimated with error.

\end{enumerate}

The remainder of the paper is organized as follows.
Section~\ref{sec:math_form} describes the problem,
Section~\ref{sec:centralized-model} formulates the Centralized Model,
Section~\ref{sec:scalable-policy-map} develops Policy Map,
Section~\ref{sec:numerical-simulation} reports the numerical results, and
Section~\ref{sec:conc} concludes.

\section{Adherence-Aware Policy Selection Problem Overview}
\label{sec:math_form}

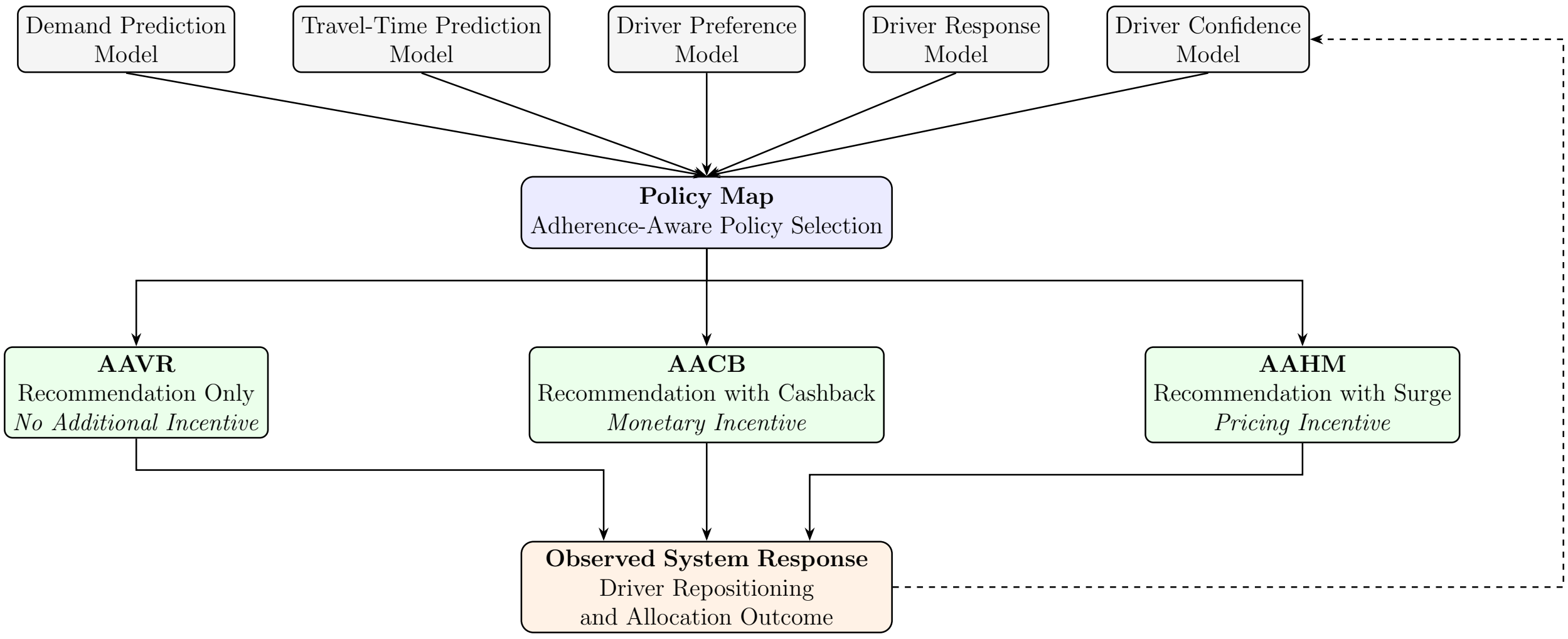
\begin{figure}[tbh]
\centering
\resizebox{\columnwidth}{!}{%
\begin{tikzpicture}[
    input/.style={
        draw,
        rounded corners=4pt,
        align=center,
        minimum width=3.1cm,
        minimum height=1.15cm,
        fill=gray!8,
        thick
    },
    widebox/.style={
        draw,
        rounded corners=6pt,
        align=center,
        text width=6.2cm,
        minimum height=1.25cm,
        thick
    },
    core/.style={
        widebox,
        fill=blue!8
    },
    policy/.style={
        draw,
        rounded corners=4pt,
        align=center,
        minimum width=4.1cm,
        minimum height=1.35cm,
        fill=green!8,
        thick
    },
    feedback/.style={
        widebox,
        fill=orange!10
    },
    arrow/.style={
        ->,
        thick,
        >=Stealth
    },
    fb/.style={
        ->,
        thick,
        dashed,
        >=Stealth
    },
    node distance=1.25cm and 1.0cm
]

\node[input] (demand)
{Demand Prediction\\Model};

\node[input, right=of demand] (travel)
{Travel-Time Prediction\\Model};

\node[input, right=of travel] (pref)
{Driver Preference\\Model};

\node[input, right=of pref] (uplift)
{Driver Response\\Model};

\node[input, right=of uplift] (conf)
{Driver Confidence\\Model};

\node[core, below=1.8cm of pref] (map)
{\textbf{Policy Map}\\
Adherence-Aware Policy Selection};

\node[policy, below left=1.7cm and 4.4cm of map] (aavr)
{\textbf{AAVR}\\
Recommendation Only\\
\emph{No Additional Incentive}};

\node[policy, below=1.7cm of map] (aacb)
{\textbf{AACB}\\
Recommendation with Cashback\\
\emph{Monetary Incentive}};

\node[policy, below right=1.7cm and 4.4cm of map] (aahm)
{\textbf{AAHM}\\
Recommendation with Surge\\
\emph{Pricing Incentive}};

\node[feedback, below=5.1cm of map] (outcome)
{\textbf{Observed System Response}\\
Driver Repositioning and Allocation Outcome};

\draw[arrow] (demand.south) -- (map.north);
\draw[arrow] (travel.south) -- (map.north);
\draw[arrow] (pref.south) -- (map.north);
\draw[arrow] (uplift.south) -- (map.north);
\draw[arrow] (conf.south) -- (map.north);

\draw[arrow]
(map.south) -- ++(0,-0.55) -| (aavr.north);

\draw[arrow]
(map.south) -- (aacb.north);

\draw[arrow]
(map.south) -- ++(0,-0.55) -| (aahm.north);

\coordinate (outcome-left)
at ([xshift=-1.8cm]outcome.north);

\coordinate (outcome-middle)
at (outcome.north);

\coordinate (outcome-right)
at ([xshift=1.8cm]outcome.north);

\draw[arrow]
(aavr.south) -- ++(0,-0.55) -| (outcome-left);

\draw[arrow]
(aacb.south) -- (outcome-middle);

\draw[arrow]
(aahm.south) -- ++(0,-0.55) -| (outcome-right);

\coordinate (feedback-right)
at ([xshift=1.8cm]aahm.east);

\draw[fb]
(outcome.east)
-- (feedback-right |- outcome.east)
|- (conf.east);

\end{tikzpicture}%
}
\caption{Adherence-aware policy selection: Policy Map selects AAVR, AACB, or AAHM for each region.}
\label{fig:policy_maps_architecture}
\end{figure}

\cref{fig:policy_maps_architecture} illustrates the adherence-aware policy selection problem. At the beginning of each decision period, a ride-hailing platform seeks to balance predicted passenger demand with the supply of idle drivers across service regions by selecting one of three \emph{policies} for each region: AAVR (Adherence-Aware Vehicle Rebalancing), a recommendation only; AACB (Adherence-Aware Cash-Back), a recommendation with cashback; and AAHM (Adherence-Aware Heat-Map), a recommendation with surge. Each idle driver targeted to a region receives an intervention under its policy, which the driver may or may not follow. The resulting repositioning and allocation outcomes shape the future distribution of supply and the drivers' confidence in the platform. Sections~\ref{sec:problem-overview}--\ref{sec:expected-supply-served-demand} model the driver decisions, confidence, preferences, passenger allocation, surge-adjusted demand, travel times and rebalancing costs, interventions, driver response, and expected regional supply.

\subsection{Driver Decision-Making Process}
\label{sec:problem-overview}

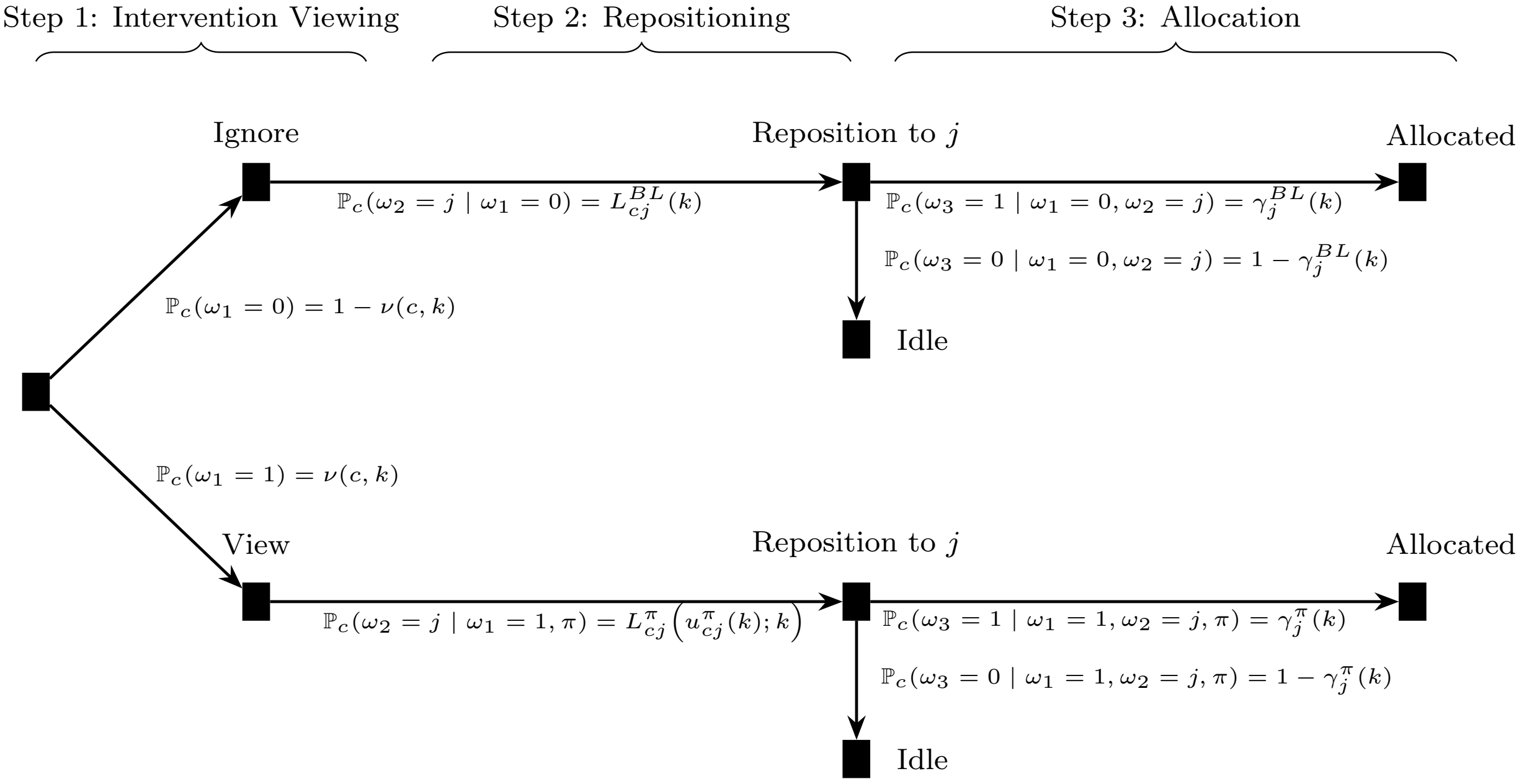
\begin{figure}[tbh]
\centering
\resizebox{\columnwidth}{!}{%
\begin{tikzpicture}[
  xscale=1.05,
  yscale=1.0,
  box/.style={
    draw,
    rectangle,
    minimum width=0.25cm,
    minimum height=0.35cm,
    inner sep=0.5pt,
    anchor=center,
    fill=black
  },
  line/.style={
    draw,
    -{Stealth[]},
    thick
  }
]

  \node[box] (start) at (0,0) {};

  \node[box] (notview) at (2,2) {};
  \node[box] (view) at (2,-2) {};

  \draw[line] (start) -- (notview);
  \draw[line] (start) -- (view);

  \node at (2.5,0.80)
    {\tiny
    \(\mathbb{P}_c(\omega_1=0)
    =1-\nu(c,k)\)};

  \node at (2.2,-0.80)
    {\tiny
    \(\mathbb{P}_c(\omega_1=1)
    =\nu(c,k)\)};

  \node at (2,2.45)
    {\scriptsize Ignore};

  \node at (2,-1.45)
    {\scriptsize View};

  \node[box] (move_bl) at (7.45,2) {};
  \node[box] (move_policy) at (7.45,-2) {};

  \draw[line] (notview) -- (move_bl);
  \draw[line] (view) -- (move_policy);

  \node at (7.45,2.45)
    {\scriptsize Reposition to \(j\)};

  \node at (7.45,-1.45)
    {\scriptsize Reposition to \(j\)};

  \node at (4.4,1.80)
    {\tiny
    \(\mathbb{P}_c(
      \omega_2=j
      \mid
      \omega_1=0
    )
    =
    L_{cj}^{BL}(k)\)};

  \node at (4.8,-2.20)
    {\tiny
    \(\mathbb{P}_c(
      \omega_2=j
      \mid
      \omega_1=1,\pi
    )
    =
    L_{cj}^{\pi}
    \!\left(
      u_{cj}^{\pi}(k);k
    \right)\)};

  \node[box] (allocated_bl) at (12.5,2) {};
  \node[box] (idle_bl) at (7.45,0.5) {};

  \draw[line] (move_bl) -- (allocated_bl);
  \draw[line] (move_bl) -- (idle_bl);

  \node at (12.85,2.45)
    {\scriptsize Allocated};

  \node at (8.05,0.5)
    {\scriptsize Idle};

  \node at (9.80,1.80)
    {\tiny
    \(\mathbb{P}_c(
      \omega_3=1
      \mid
      \omega_1=0,\omega_2=j
    )
    =
    \gamma_j^{BL}(k)\)};

  \node at (10.00,1.25)
    {\tiny
    \(\mathbb{P}_c(
      \omega_3=0
      \mid
      \omega_1=0,\omega_2=j
    )
    =
    1-\gamma_j^{BL}(k)\)};

  \node[box] (allocated_policy) at (12.5,-2) {};
  \node[box] (idle_policy) at (7.45,-3.5) {};

  \draw[line] (move_policy) -- (allocated_policy);
  \draw[line] (move_policy) -- (idle_policy);

  \node at (12.85,-1.45)
    {\scriptsize Allocated};

  \node at (8.05,-3.5)
    {\scriptsize Idle};

  \node at (9.80,-2.20)
    {\tiny
    \(\mathbb{P}_c(
      \omega_3=1
      \mid
      \omega_1=1,\omega_2=j,\pi
    )
    =
    \gamma_j^{\pi}(k)\)};

  \node at (10.00,-2.75)
    {\tiny
    \(\mathbb{P}_c(
      \omega_3=0
      \mid
      \omega_1=1,\omega_2=j,\pi
    )
    =
    1-\gamma_j^{\pi}(k)\)};

  \draw[
    decorate,
    decoration={
      brace,
      amplitude=5pt
    }
  ]
  (0,3.15) -- (3,3.15)
  node[
    midway,
    yshift=0.40cm
  ]
  {\scriptsize Step 1: Intervention Viewing};

  \draw[
    decorate,
    decoration={
      brace,
      amplitude=5pt
    }
  ]
  (3.6,3.15) -- (7.4,3.15)
  node[
    midway,
    yshift=0.40cm
  ]
  {\scriptsize Step 2: Repositioning};

  \draw[
    decorate,
    decoration={
      brace,
      amplitude=5pt
    }
  ]
  (7.8,3.15) -- (12.9,3.15)
  node[
    midway,
    yshift=0.40cm
  ]
  {\scriptsize Step 3: Allocation};

\end{tikzpicture}%
}
\caption{Sequential driver-decision model under policy \(\pi\) targeting region \(j\), in which \(\nu(c,k)\) is the probability of viewing the intervention, \(L_{cj}^{BL}(k)\) and \(L_{cj}^{\pi}(u_{cj}^{\pi}(k);k)\) are the probabilities of repositioning to region \(j\) without and with a viewed intervention, and \(\gamma_j^{BL}(k)\) and \(\gamma_j^{\pi}(k)\) are the corresponding probabilities of passenger allocation after repositioning to region \(j\).}
\label{fig:decision_tree}
\end{figure}

The platform operates over a directed transportation network \(\mathcal G=(\mathcal J,\mathcal E)\) with service regions \(\mathcal J\) and travel links \(\mathcal E\). Time is divided into decision periods \(k\in\mathcal K=\{1,2,\ldots\}\) of duration \(H\), at the beginning of which the platform issues repositioning interventions. Let \(\mathcal C(k)\) denote the set of idle drivers in period \(k\), \(o_c(k)\in\mathcal J\) the current region of driver \(c\), and \(\mathcal J_c(k)\subseteq\mathcal J\) the set of regions the driver can reach within one period, defined formally in \cref{sec:travel-cost-fare}. Table~\ref{tab:notation} summarizes the notation used throughout the paper. Let \(\pi\in\Pi:=\{\mathrm{AAVR},\mathrm{AACB},\mathrm{AAHM}\}\) denote the policy selected for a region.
Given an intervention under policy \(\pi\) targeting a reachable region \(j\in\mathcal J_c(k)\), the response of driver \(c\in\mathcal C(k)\) is modeled on the probability space
\begin{equation}
\left(
\Omega_c(k),\mathcal F_c(k),\mathbb P_c
\right),
\qquad
\Omega_c(k)
=
\{0,1\}
\times
\mathcal J_c(k)
\times
\{0,1\}.
\label{eq:driver-random-experiment}
\end{equation}
An outcome \(\omega=(\omega_1,\omega_2,\omega_3)\in\Omega_c(k)\) describes three successive stages. The variable \(\omega_1\in\{0,1\}\) indicates whether the platform intervention is viewed. The variable \(\omega_2\in\mathcal J_c(k)\) identifies the region selected for
repositioning. Finally, \(\omega_3\in\{0,1\}\) represents the allocation outcome after repositioning, with \(\omega_3=1\) denoting passenger allocation and \(\omega_3=0\) denoting that the driver remains idle. If the intervention is not viewed, the destination follows the driver's baseline preference; otherwise, it depends on the selected policy and its intervention. \cref{fig:decision_tree} summarizes this sequential response model.

\subsection{Driver Confidence}
\label{sec:driver-conf}

For each driver \(c\in\mathcal C(k)\) in decision period \(k\in\mathcal K\), the driver confidence \(\nu(c,k)\in[0,1]\) captures the driver's
confidence in the platform, measured as the probability that the driver
views an intervention in that period. It reflects the driver's
trust in the recommender system, independently of the driver's subsequent
response to the intervention. The recommended region and any accompanying
cashback or surge level are revealed
to the driver only upon viewing. In the first stage of the driver-decision process,
\begin{equation}
\mathbb P_c(\omega_1=1)
=
\nu(c,k),
\qquad
\mathbb P_c(\omega_1=0)
=
1-\nu(c,k),
\label{eq:driver-confidence}
\end{equation}
where \(\omega_1=1\) indicates that the intervention is viewed and
\(\omega_1=0\) that it is not viewed. Defined separately for each driver and decision period, confidence
varies across drivers and evolves over time with the allocation outcome: when a
driver views and follows a recommendation, confidence increases if the
driver is subsequently allocated a passenger and decreases if the driver
remains idle, as in Beta models of human trust in automation~\citep{josang2002beta,guo2021modeling,rodriguez2023review}.

\subsection{Driver Preference}
\label{sec:location-choice-probabilities}

For each driver \(c\in\mathcal C(k)\), let \(L_{cj}^{BL}(k)\) denote the
probability that the driver repositions to region
\(j\in\mathcal J_c(k)\) when the platform intervention is not viewed. We
refer to this probability as the driver's preference for repositioning to
region \(j\). The superscript \(BL\) denotes the baseline case in which the
driver's destination choice is not influenced by a platform intervention:
\begin{equation}
L_{cj}^{BL}(k)
:=
\mathbb P_c
\left(
\omega_2=j
\,\middle|\,
\omega_1=0
\right).
\label{eq:baseline-location-choice}
\end{equation}
The driver preferences form a probability distribution over the reachable
regions and therefore satisfy
\begin{equation}
L_{cj}^{BL}(k)\geq0,
\qquad
\sum_{j\in\mathcal J_c(k)}
L_{cj}^{BL}(k)=1.
\label{eq:baseline-location-probability}
\end{equation}

\subsection{Passenger Allocation}
\label{sec:passenger-allocation}

The final stage of the driver-decision process determines whether a driver
who repositions to region \(j\) is allocated a passenger during period \(k\).
Let \(\gamma_j^{BL}(k)\in[0,1]\) denote this allocation probability in the
baseline case, where the intervention is not viewed, and
\(\gamma_j^{\pi}(k)\in[0,1]\) the corresponding probability when the
intervention is viewed under policy \(\pi\in\Pi\):
\begin{equation}
\mathbb P_c\!\left(\omega_3=1\,\middle|\,\omega_1=0,\,\omega_2=j\right)
=
\gamma_j^{BL}(k),
\qquad
\mathbb P_c\!\left(\omega_3=1\,\middle|\,\omega_1=1,\,\omega_2=j,\,\pi\right)
=
\gamma_j^{\pi}(k).
\label{eq:allocation-probability}
\end{equation}
These probabilities depend on the number of idle drivers relative to
passenger demand in region \(j\). They complete the driver-decision process
but are not used directly in the optimization models. Passenger demand, in turn, depends on the
regional surge level, as described next.

\subsection{Surge-Adjusted Passenger Demand}
\label{sec:surge-adjusted-demand}

For each region \(j\in\mathcal J\) and decision period \(k\), let \(\lambda_j(k,z)\geq0\) denote the expected number of passengers arriving
in region \(j\) during period \(k\) when the regional surge level is \(z\in\mathcal Z_j:=[0,\bar z_j]\), where \(\bar z_j\) denotes the maximum allowable surge level in region \(j\). The expected demand without surge, referred to as the baseline demand, is denoted by \(\lambda_j(k,0)\). Under surge level \(z\), the platform and driver components of the
average fare in region \(j\) are \(r_j^P(k)[1+z]\) and \(r_j^D(k)[1+z]\),
where the base fare components \(r_j^P(k),r_j^D(k)>0\) are exogenous inputs determined by the trip distances from region \(j\) and independent of demand and surge (\cref{sec:sim-setup}),
so serving the expected demand yields the platform revenue
\(r_j^P(k)[1+z]\lambda_j(k,z)\). The expected demand satisfies the
following conditions.

\begin{assumption}
\label{asm:surge-demand}
For each region \(j\in\mathcal J\) and decision period \(k\), (i)
\(\lambda_j(k,z)\) is nonincreasing and continuous in \(z\) on
\(\mathcal Z_j\), (ii) the revenue \(r_j^P(k)[1+z]\lambda_j(k,z)\) is quasi-concave in \(z\) on
\(\mathcal Z_j\), and (iii) \(\lambda_j(k,\bar z_j)=0\).
\end{assumption}

\noindent Condition~(i) requires that a higher surge does not increase
passenger demand. By condition~(ii), the revenue is nondecreasing in \(z\) below any of its
maximizers and nonincreasing above it, and, because it is continuous on the
compact interval \(\mathcal Z_j\) by condition~(i), its set of maximizers is
nonempty and closed. Condition~(iii) requires that demand vanishes at the
maximum surge level. These conditions are not restrictive; for example, they hold
for the ride-hailing demand models of \citet{bimpikis2019spatial} and
\citet{turan2020dynamic}, in which the passengers' willingness to pay is
uniformly distributed.

\subsection{Travel Times and Rebalancing Costs}
\label{sec:travel-cost-fare}

For each driver \(c\in\mathcal C(k)\) and region
\(j\in\mathcal J\), let \(T_{cj}(k)\) denote the expected travel time from
the driver's current location to region \(j\). The regions that driver \(c\)
can reach within one decision period form the set
\begin{equation}
\mathcal J_c(k)
:=
\left\{
j\in\mathcal J:
T_{cj}(k)\leq H
\right\}.
\label{eq:reachable-region-set}
\end{equation}
For each feasible driver--region pair, \(Q_{cj}(k)\) denotes the
rebalancing cost incurred by driver \(c\) when traveling to region \(j\), computed as the fuel cost of the travel distance (\cref{sec:sim-setup}).
For the current region \(j=o_c(k)\), \(T_{cj}(k)\) and \(Q_{cj}(k)\) are
the travel time and the cost of cruising within the region, so that
\(Q_{cj}(k)>0\) for every reachable region.

\subsection{Adherence-Aware Policies and Interventions}
\label{sec:intervention-policies}

The interventions under each policy \(\pi\in\Pi\) are defined below.

\begin{itemize}

\item \emph{AAVR (Adherence-Aware Vehicle Rebalancing):}
The platform recommends region \(j\) as the repositioning destination for driver \(c\). The binary variable \(x_{cj}^{VR}(k)\in\{0,1\}\) equals one if this recommendation is issued and zero otherwise.

\item \emph{AACB (Adherence-Aware Cash-Back):}
The platform recommends region \(j\) to driver \(c\) and may offer to reimburse the associated rebalancing cost \(Q_{cj}(k)\). The binary variables \(x_{cj}^{CB}(k),y_{cj}^{CB}(k)\in\{0,1\}\) represent the recommendation and cashback decisions, respectively. The condition
\(y_{cj}^{CB}(k)\leq x_{cj}^{CB}(k)\) ensures that cashback can be offered only when the corresponding recommendation is issued.

\item \emph{AAHM (Adherence-Aware Heat-Map):}
The platform recommends region \(j\) to driver \(c\) and communicates its regional surge level \(z_j^{HM}(k)\in\mathcal Z_j\), as displayed to drivers on the surge heat map of ride-hailing platforms, whose visibility is known to influence driver relocation~\citep{lu2018surge}. The binary variable \(x_{cj}^{HM}(k)\in\{0,1\}\) equals one if the recommendation and surge level
are presented to the driver and zero otherwise.
\end{itemize}

For policy \(\pi\), the intervention associated with driver \(c\) and region
\(j\) is represented by
\begin{equation}
u_{cj}^{\pi}(k) :=
\begin{cases}
x_{cj}^{VR}(k),
& \pi=\mathrm{AAVR},\\[2pt]
\bigl(x_{cj}^{CB}(k),y_{cj}^{CB}(k)\bigr),
& \pi=\mathrm{AACB},\\[2pt]
\bigl(x_{cj}^{HM}(k),z_j^{HM}(k)\bigr),
& \pi=\mathrm{AAHM}.
\end{cases}
\label{eq:policy-intervention-vector}
\end{equation}
\begin{table*}[p]
\centering
\caption{Notation used in the adherence-aware policy selection problem.}
\label{tab:notation}
\renewcommand{\arraystretch}{1.12}
\setlength{\tabcolsep}{4pt}
\footnotesize
\begin{tabularx}{\textwidth}{
    >{\raggedright\arraybackslash}p{0.29\textwidth}
    >{\raggedright\arraybackslash}X}
\toprule
\textbf{Notation} & \textbf{Definition} \\
\midrule
\multicolumn{2}{@{}l}{\textit{Centralized Model}}\\[1pt]

\(\mathcal J;\;\mathcal J_c(k);\;\Pi\)
&
Set of service regions; set of regions reachable by driver \(c\) within
decision period \(k\); set of intervention policies
\(\Pi=\{\text{AAVR},\text{AACB},\text{AAHM}\}\).\\

\(\mathcal C(k);\;H;\;T_{cj}(k);\;Q_{cj}(k)\)
&
Set of idle drivers available in period \(k\); duration of one decision
period; expected travel time from driver \(c\)'s current location to region
\(j\); corresponding rebalancing cost.\\

\(r_j^P(k);\;r_j^D(k)\)
&
Platform and driver components of the average fare for trips from region \(j\).\\

\(\lambda_j(k,z);\;\lambda_j(k,0)\)
&
Expected passenger arrivals in region \(j\) under surge level \(z\);
baseline expected demand without surge.\\

\(\nu(c,k)\)
&
Driver confidence: probability that driver \(c\) views the platform
intervention during decision period \(k\).\\

\(L_{cj}^{BL}(k);\;
L_{cj}^{\pi}(u_{cj}^{\pi}(k);k)\)
&
Driver preference: probability that driver \(c\) repositions to region
\(j\) when the intervention is not viewed; conditional probability of repositioning to
\(j\) after viewing intervention \(u_{cj}^{\pi}(k)\), with \(\pi\in\Pi\).\\

\(F_{c\ell}^{\pi}
\bigl(u_c^\pi(k),L_{cj}^{BL}(k)\bigr)\)
&
Conditional probability that driver \(c\) repositions to non-target region
\(\ell\) after viewing a policy-\(\pi\) intervention targeting region \(j\),
with \(\pi\in\Pi\).\\

\(u_{cj}^{\pi}(k);\;u_c^\pi(k)\)
&
Policy-\(\pi\) intervention targeting region \(j\); corresponding
intervention vector over all regions reachable by driver \(c\), with
\(\pi\in\Pi\).\\

\(U_{cj}^{VR}(k);\;U_{cj}^{CB}(k);\;
U_{cj}^{HM}(z;k)\)
&
Target-region probability uplift under AAVR; additional uplift induced by
cashback under AACB; uplift induced by surge level \(z\) under AAHM.\\

\(x_{cj}^{\pi}(k);\;y_{cj}^{CB}(k)\)
&
Binary variable indicating whether driver \(c\) is recommended region \(j\)
under policy \(\pi\in\Pi\); binary cashback decision.\\

\(z_j^{HM}(k);\;\bar z_j;\;\mathcal Z_j\)
&
AAHM surge level selected for region \(j\); maximum allowable surge level;
feasible surge interval \(\mathcal Z_j:=[0,\bar z_j]\).\\

\(w_j^\pi(k);\;p_{c\ell}(k);\;a_\ell(k)\)
&
Binary variable indicating whether policy \(\pi\in\Pi\) is selected for
region \(j\); probability that driver \(c\) repositions to region \(\ell\);
expected served demand in region \(\ell\).\\

\midrule
\multicolumn{2}{@{}l}{\textit{Policy Map}}\\[1pt]

\(\mathcal C_j^{\mathrm{tag}};\;N_j;\;S_j^-;\;\bar L_j^{BL}\)
&
Pool of drivers tagged to region \(j\); its size; baseline supply to
region \(j\) from drivers outside the pool; pool average of the baseline
preference.\\

\(\bar U_j^{VR};\;\bar U_j^{CB};\;
\bar U_j^{HM}(z)\)
&
Pool averages of the uplifts \(U_{cj}^{VR}\), \(U_{cj}^{CB}\), and
\(U_{cj}^{HM}(z)\).\\

\(\hat x_j^\pi;\;\hat y_j^{CB}\)
&
Fraction of the pool recommended region \(j\) under policy \(\pi\in\Pi\);
fraction offered cashback under AACB.\\

\(\hat\mu_j^{VR};\;\hat\mu_j^{CB};\;
\hat\mu_j^{HM}\)
&
Planned fraction of the pool tagged to region \(j\) that repositions to
\(j\) under AAVR, AACB, and AAHM.\\

\(a_j^\pi;\;\rho_j^\pi;\;
a_j^{\pi\star};\;\rho_j^{\pi\star}\)
&
Planned served demand and planned platform profit under policy
\(\pi\in\Pi\); corresponding values at the maximum planned profit.\\

\(\bar\kappa_j^{CB}\)
&
Pool average of the expected cashback cost.\\

\(z_{s,j};\;z_{e,j}(N_j);\;\tilde\lambda_j(z)\)
&
Optimal surge level, the maximizer of the platform profit when supply is
sufficient; balancing surge level; residual demand
\(\lambda_j(z)-S_j^-\).\\

\bottomrule
\end{tabularx}
\end{table*}

\subsection{Driver Response}
\label{sec:driver-uplift-model}

Consider driver \(c\in\mathcal C(k)\), target region \(j\in\mathcal J_c(k)\),
and policy \(\pi\in\Pi\). Conditional on viewing the intervention, the driver
repositions to the target region with probability \(L_{cj}^{\pi}\) and to a
non-target region \(\ell\neq j\) with probability \(F_{c\ell}^{\pi}\):
\begin{equation}
\mathbb P_c\!\left(
\omega_2=\ell
\,\middle|\,
\omega_1=1,\,
\pi,\,
u_c^\pi(k)
\right)
=
\begin{cases}
L_{cj}^{\pi}\!\left(u_{cj}^{\pi}(k);k\right),
& \ell=j,
\\[0.6em]
F_{c\ell}^{\pi}\!\left(u_c^\pi(k),L_{cj}^{BL}(k)\right),
& \ell\neq j,\;L_{cj}^{BL}(k)<1,
\\[0.6em]
0,
& \ell\neq j,\;L_{cj}^{BL}(k)=1,
\end{cases}
\label{eq:view-conditioned-location-choice}
\end{equation}
where \(u_c^{\pi}(k)\) is the driver's intervention vector over all reachable
regions and the non-target probabilities absorb the remaining mass:
\begin{equation}
u_c^{\pi}(k)
:=
\left[
u_{c\ell}^{\pi}(k):
\ell\in\mathcal J_c(k)
\right],
\qquad
\sum_{\ell\in\mathcal J_c(k)\setminus\{j\}}
F_{c\ell}^{\pi}\!\left(u_c^\pi(k),L_{cj}^{BL}(k)\right)
=
1-L_{cj}^{\pi}\!\left(u_{cj}^{\pi}(k);k\right).
\label{eq:non-target-probability-normalization}
\end{equation}
When \(L_{cj}^{BL}(k)=1\), the target is the only region in the driver's
baseline support, and \(L_{cj}^{\pi}(u_{cj}^{\pi}(k);k)=1\).

Let \(P_{cj\ell}^{\pi}(k)\) denote the unconditional probability that driver
\(c\) selects region \(\ell\) when region \(j\) is targeted under policy
\(\pi\). Conditioning on whether the intervention is viewed and substituting
\eqref{eq:view-conditioned-location-choice} gives
\begin{equation}
P_{cj\ell}^{\pi}(k)
=
\begin{cases}
L_{cj}^{BL}(k)
+\nu(c,k)
\left[
L_{cj}^{\pi}\!\left(u_{cj}^{\pi}(k);k\right)
-L_{cj}^{BL}(k)
\right],
& \ell=j,
\\[0.6em]
L_{c\ell}^{BL}(k)
+\nu(c,k)
\left[
F_{c\ell}^{\pi}\!\left(u_c^\pi(k),L_{cj}^{BL}(k)\right)
-L_{c\ell}^{BL}(k)
\right],
& \ell\neq j,\;L_{cj}^{BL}(k)<1,
\\[0.6em]
0,
& \ell\neq j,\;L_{cj}^{BL}(k)=1,
\end{cases}
\label{eq:policy-transition-probability}
\end{equation}
which are nonnegative and sum to one over \(\mathcal J_c(k)\). The probability
\(P_{cjj}^{\pi}(k)\) of repositioning to the recommended region is the adherence
of driver \(c\) to the intervention; it is nondecreasing in both the confidence
\(\nu(c,k)\) and the response \(L_{cj}^{\pi}\) to the viewed intervention.

The policies differ only in the target-region response. We define the
\emph{uplift} as the resulting increase in the probability of selecting the
target region:
\begin{enumerate}

\item \emph{AAVR.} The intervention is \(u_{cj}^{VR}(k)=x_{cj}^{VR}(k)\), and
\(L_{cj}^{VR}(1;k)\) denotes the probability of selecting the recommended
region. The uplift and target-region probability are
\begin{equation}
U_{cj}^{VR}(k)
:=
\nu(c,k)
\left[
L_{cj}^{VR}(1;k)
-
L_{cj}^{BL}(k)
\right],
\enspace
P_{cjj}^{VR}(k)
=
L_{cj}^{BL}(k)
+
U_{cj}^{VR}(k).
\label{eq:vr-uplift}
\end{equation}

\item \emph{AACB.} The intervention is
\(u_{cj}^{CB}(k)=(x_{cj}^{CB}(k),y_{cj}^{CB}(k))\), and
\(L_{cj}^{CB}(1,y;k)\), \(y\in\{0,1\}\), denotes the probability of selecting
the recommended region with or without cashback. A recommendation without
cashback is equivalent to AAVR, i.e., \(L_{cj}^{CB}(1,0;k)=L_{cj}^{VR}(1;k)\).
The additional cashback uplift and the target-region probability are
\begin{equation}
U_{cj}^{CB}(k)
:=
\nu(c,k)
\left[
L_{cj}^{CB}(1,1;k)
-
L_{cj}^{CB}(1,0;k)
\right],
\enspace
P_{cjj}^{CB}(k)
=
P_{cjj}^{VR}(k)
+
U_{cj}^{CB}(k)\,y_{cj}^{CB}(k).
\label{eq:cb-uplift}
\end{equation}

\item \emph{AAHM.} The intervention is
\(u_{cj}^{HM}(k)=(x_{cj}^{HM}(k),z_j^{HM}(k))\), and \(L_{cj}^{HM}(1,z;k)\)
denotes the probability of selecting the recommended region when surge level
\(z\in\mathcal Z_j\) is displayed. The uplift and target-region probability
are
\begin{equation}
U_{cj}^{HM}(z;k)
:=
\nu(c,k)
\left[
L_{cj}^{HM}(1,z;k)
-
L_{cj}^{BL}(k)
\right],
\enspace
P_{cjj}^{HM}(k)
=
L_{cj}^{BL}(k)
+
U_{cj}^{HM}(z_j^{HM}(k);k).
\label{eq:hm-uplift}
\end{equation}

\end{enumerate}

\begin{definition}[Policy-response ordering]
\label{def:policy-response-ordering}
\emergencystretch=2em
The driver responses satisfy the \emph{policy-response ordering} if, for
every driver \(c\), reachable region \(j\), and decision period \(k\), a
recommendation does not make the recommended region less likely than the
baseline preference, cashback does not make it less likely than a
recommendation alone, and AAHM at zero surge reduces to AAVR,
\begin{equation}
L_{cj}^{CB}(1,1;k)
\geq
L_{cj}^{CB}(1,0;k)
=
L_{cj}^{VR}(1;k)
\geq
L_{cj}^{BL}(k),
\qquad
L_{cj}^{HM}(1,0;k)
=
L_{cj}^{VR}(1;k),
\label{eq:vr-cb-response-ordering}
\end{equation}
and a higher displayed surge does not make the recommended region less
likely, i.e., \(L_{cj}^{HM}(1,z;k)\) is nondecreasing and continuous in
\(z\) over \(\mathcal Z_j\).
\end{definition}

\subsection{Expected Regional Supply}
\label{sec:expected-supply-served-demand}

Let \(\mathcal C_\ell(k)\) denote the set of idle drivers that can reach
region \(\ell\) within period \(k\), and let each driver receive at most one
recommendation \(x_{cj}^{\pi}(k)\) across policies and regions:
\begin{equation}
\mathcal C_{\ell}(k)
:=
\left\{
c\in\mathcal C(k):
T_{c\ell}(k)\leq H
\right\},
\qquad
\sum_{j\in\mathcal J_c(k)}
\sum_{\pi\in\Pi}
x_{cj}^{\pi}(k)
\leq 1,
\quad
c\in\mathcal C(k).
\label{eq:one-recommendation}
\end{equation}
The probability \(p_{c\ell}(k)\) that driver \(c\in\mathcal C_\ell(k)\)
repositions to region \(\ell\) follows the baseline preference if no
recommendation is issued and the transition probability of the selected
intervention otherwise:
\begin{equation}
p_{c\ell}(k)
:=
\Bigl(
1-
\sum_{j\in\mathcal J_c(k)}
\sum_{\pi\in\Pi}
x_{cj}^{\pi}(k)
\Bigr)
L_{c\ell}^{BL}(k)
+
\sum_{j\in\mathcal J_c(k)}
\sum_{\pi\in\Pi}
x_{cj}^{\pi}(k)\,P_{cj\ell}^{\pi}(k).
\label{eq:driver-regional-arrival-probability}
\end{equation}
The realized idle-driver supply \(\mathsf S_{\ell}(k)\) in region \(\ell\)
counts the drivers that reposition there, and its expectation is
\begin{equation}
\mathsf S_{\ell}(k)
:=
\sum_{c\in\mathcal C_{\ell}(k)}
\mathbbm{1}\{\omega_2=\ell\},
\qquad
\mathbb E\bigl[\mathsf S_{\ell}(k)\bigr]
=
\sum_{c\in\mathcal C_{\ell}(k)}
p_{c\ell}(k).
\label{eq:expected-regional-supply}
\end{equation}
Since served passengers cannot exceed either arriving demand or available
supply, we use
\begin{equation}
\min\Bigl\{
\lambda_\ell\bigl(k,z_\ell^{HM}(k)\bigr),\;
\mathbb E\bigl[\mathsf S_\ell(k)\bigr]
\Bigr\}
\label{eq:expected-served-demand}
\end{equation}
as a surrogate for the expected served demand, where \(z_\ell^{HM}(k)\) is
the surge level in region \(\ell\), equal to zero unless AAHM is deployed
there. By Jensen's inequality, this surrogate upper-bounds the expected number of
realized matches, since the minimum is concave. The Centralized Model in
\cref{sec:centralized-model} and Policy Map in \cref{sec:scalable-policy-map}
use it to compute the platform revenue in their objectives.

\section{Centralized Model for Adherence-Aware Policy Selection}
\label{sec:centralized-model}

At each decision period, the \emph{Centralized Model} jointly selects one
policy from \(\Pi\) for each region and the intervention offered to each idle
driver. In addition to the intervention variables \(x_{cj}^{\pi}(k)\),
\(y_{cj}^{CB}(k)\), and \(z_j^{HM}(k)\) defined in
\cref{sec:intervention-policies}, let \(w_j^\pi(k)\in\{0,1\}\) equal one if
policy \(\pi\in\Pi\) is selected for region \(j\in\mathcal J\), and let
\(a_\ell(k)\geq0\) denote the expected served demand in region \(\ell\),
which represents the surrogate \eqref{eq:expected-served-demand}. Let
\(\mathbf x(k)\), \(\mathbf y(k)\), \(\mathbf w(k)\), \(\mathbf z(k)\), and
\(\mathbf a(k)\) collect these variables over all drivers, regions, and
policies.

\subsection{Objective Function}
\label{sec:centralized-model-objective}

The Centralized Model maximizes the expected platform profit \(J(k)\),
defined as the expected platform revenue minus the expected cashback
payment. The
expected platform revenue is the platform's share of the fare from served
passengers, scaled up by the surge level in AAHM regions, and the expected
cashback payment is the rebalancing cost reimbursed to drivers who view and
follow a cashback offer:
\begin{equation}
J(k)
:=
\sum_{\ell\in\mathcal J}
r_\ell^P(k)\bigl[1+z_\ell^{HM}(k)\bigr]a_\ell(k)
-
\sum_{c\in\mathcal C(k)}
\sum_{j\in\mathcal J_c(k)}
Q_{cj}(k)\,\nu(c,k)L_{cj}^{CB}(1,1;k)\,y_{cj}^{CB}(k).
\label{eq:centralized-objective}
\end{equation}

\subsection{Centralized Optimization Model}
\label{sec:centralized-model-optimization}

The Centralized Model maximizes \(J(k)\) in \eqref{eq:centralized-objective}
subject to constraints \eqref{eq:centralized-model-b}--\eqref{eq:centralized-model-f}:
\begin{subequations}
\label{eq:centralized-model}
\begin{align}
&\max_{\mathbf x,\mathbf y,\mathbf w,\mathbf z,\mathbf a}
\ J(k)
\label{eq:centralized-model-a}
\\
&\text{s.t.}\ \
\sum_{\pi\in\Pi}w_j^\pi(k)=1,\quad
z_j^{HM}(k)\leq\bar z_j\,w_j^{HM}(k),
\quad j\in\mathcal J,
\label{eq:centralized-model-b}
\\
&\phantom{\text{s.t.}\ \ }
\sum_{\pi\in\Pi}\sum_{j\in\mathcal J_c(k)}x_{cj}^{\pi}(k)\leq1,
\quad c\in\mathcal C(k),
\label{eq:centralized-model-c}
\\
&\phantom{\text{s.t.}\ \ }
x_{cj}^\pi(k)\leq w_j^\pi(k),\quad
y_{cj}^{CB}(k)\leq x_{cj}^{CB}(k),
\quad \pi\in\Pi,\ c\in\mathcal C(k),\ j\in\mathcal J_c(k),
\label{eq:centralized-model-d}
\\
&\phantom{\text{s.t.}\ \ }
0\leq a_\ell(k)\leq
\min\Bigl\{\lambda_\ell\bigl(k,z_\ell^{HM}(k)\bigr),\
\sum_{c\in\mathcal C_\ell(k)}p_{c\ell}(k)\Bigr\},
\quad \ell\in\mathcal J,
\label{eq:centralized-model-e}
\\
&\phantom{\text{s.t.}\ \ }
x_{cj}^\pi(k),\,y_{cj}^{CB}(k),\,w_j^\pi(k)\in\{0,1\},\quad
z_j^{HM}(k)\in[0,\bar z_j].
\label{eq:centralized-model-f}
\end{align}
\end{subequations}
Constraint~\eqref{eq:centralized-model-b} assigns exactly one policy to each
region and permits a positive surge level only under AAHM.
Constraint~\eqref{eq:centralized-model-c} states the one-recommendation
condition \eqref{eq:one-recommendation}, and~\eqref{eq:centralized-model-d} restricts
recommendations to the policy selected for the target region and allows
cashback only with an AACB recommendation. Constraint~\eqref{eq:centralized-model-e} bounds
served demand by surge-adjusted demand and expected supply, with
\(p_{c\ell}(k)\) given by \eqref{eq:driver-regional-arrival-probability};
because \(a_\ell(k)\) is rewarded in the objective, it attains the surrogate
\eqref{eq:expected-served-demand} at optimality, and
\eqref{eq:centralized-model-f} specifies the variable domains. The binary variables, the
bilinear surge--demand terms in the objective, and the dependence of
\(\lambda_\ell\) and \(L_{cj}^{HM}\) on the surge level make
\eqref{eq:centralized-model} a mixed-integer nonconvex program. The number of binary variables grows with the product of the numbers of drivers, regions, and policies, which makes the model intractable within a decision period for a city-scale fleet and motivates the scalable Policy Map.

\section{Policy Map: Scalable Adherence-Aware Supply-Demand Balancing}
\label{sec:scalable-policy-map}

\emph{Policy Map} is a scalable heuristic for the adherence-aware policy selection problem that, instead of solving the Centralized Model~\eqref{eq:centralized-model}, computes recommendation, cashback, and surge decisions for each region from aggregate regional responses. \Cref{sec:aggregate-regional-response} defines the aggregate regional flows, \cref{sec:regional-policy-decisions} derives the decisions of each policy and the conditions for selecting among them, and \cref{sec:policy-map-algorithm} presents the algorithm. To simplify notation, the time index \(k\) is omitted in this section, as all quantities refer to the current decision period.

\subsection{Aggregate Regional Flows}
\label{sec:aggregate-regional-response}
\label{sec:policy-map-closed-form-derivation}

Policy Map decomposes the network-level problem into regional subproblems by
\emph{tagging} each idle driver to at most one region that it can reach
within one decision period of duration \(H\). A driver tagged to a region
either receives an intervention toward that region or receives no
intervention. Let \(\mathcal C_j^{\mathrm{tag}}\) denote the pool of
drivers tagged to region \(j\) and \(N_j:=|\mathcal C_j^{\mathrm{tag}}|>0\)
its size. For
each region \(j\), Policy Map decides the fraction \(\hat x_j^{\pi}\in[0,1]\)
of the drivers in \(\mathcal C_j^{\mathrm{tag}}\) that is recommended region
\(j\) under policy \(\pi\), the fraction \(\hat y_j^{CB}\in[0,\hat x_j^{CB}]\)
of these drivers that is also
offered cashback under AACB, and the surge level \(z_j^{HM}\) under AAHM. The driver-level decisions select the recipients uniformly at random within
the pool, so that their expected uplift equals the pool average and
\begin{equation}
\sum_{c\in\mathcal C_j^{\mathrm{tag}}}x_{cj}^{\pi}
=\operatorname{round}\bigl(N_j\hat x_j^{\pi}\bigr),
\qquad
\sum_{c\in\mathcal C_j^{\mathrm{tag}}}y_{cj}^{CB}
=\operatorname{round}\bigl(N_j\hat y_j^{CB}\bigr).
\label{eq:fraction-to-driver}
\end{equation}
An intervention raises the probability that a tagged driver repositions to
region \(j\) above its baseline probability by the uplift
\eqref{eq:vr-uplift}--\eqref{eq:hm-uplift}. Replacing these driver-level
quantities with pool averages and the driver-level decisions with the
fractions, we define the planned fraction \(\hat\mu_j^\pi\) of the pool that
repositions to region \(j\) under each policy as
\begin{equation}
\begin{gathered}
\hat\mu_j^{VR}\bigl(\hat x_j^{VR}\bigr)
:=\bar L_j^{BL}+\bar U_j^{VR}\hat x_j^{VR},
\qquad
\hat\mu_j^{CB}\bigl(\hat x_j^{CB},\hat y_j^{CB}\bigr)
:=\bar L_j^{BL}+\bar U_j^{VR}\hat x_j^{CB}+\bar U_j^{CB}\hat y_j^{CB},
\\
\hat\mu_j^{HM}\bigl(\hat x_j^{HM},z_j^{HM}\bigr)
:=\bar L_j^{BL}+\bar U_j^{HM}\bigl(z_j^{HM}\bigr)\hat x_j^{HM},
\end{gathered}
\label{eq:aggregate-response}
\end{equation}
where the pool averages of the baseline preference and of the uplifts are
defined as
\begin{equation}
\thickmuskip=1mu
\bar L_j^{BL}:=\frac{\sum_{c\in\mathcal C_j^{\mathrm{tag}}}L_{cj}^{BL}}{N_j},
\;
\bar U_j^{VR}:=\frac{\sum_{c\in\mathcal C_j^{\mathrm{tag}}}U_{cj}^{VR}}{N_j},
\;
\bar U_j^{CB}:=\frac{\sum_{c\in\mathcal C_j^{\mathrm{tag}}}U_{cj}^{CB}}{N_j},
\;
\bar U_j^{HM}(z):=\frac{\sum_{c\in\mathcal C_j^{\mathrm{tag}}}U_{cj}^{HM}(z)}{N_j}.
\label{eq:pool-averages}
\end{equation}
Each driver in the pool is recommended region \(j\) with probability
\(\hat x_j^{\pi}\) and, under AACB, offered cashback with probability
\(\hat y_j^{CB}\), so the planned expected supply from the pool to region
\(j\) is defined as \(N_j\hat\mu_j^\pi\).

\subsection{Regional Policy Decisions}
\label{sec:regional-policy-decisions}

Without intervention, each driver that can reach region \(j\) repositions
there with its baseline probability \(L_{cj}^{BL}\). The baseline supply
\(S_j^-\) from drivers outside the pool and the total baseline supply
\(S_j^0\) to region \(j\) are defined as
\begin{equation}
S_j^-
:=
\sum_{c\notin\mathcal C_j^{\mathrm{tag}}:\,j\in\mathcal J_c}
L_{cj}^{BL},
\qquad
S_j^0
:=
S_j^-+N_j\bar L_j^{BL}
=
\sum_{c:\,j\in\mathcal J_c}L_{cj}^{BL}.
\label{eq:baseline-supply}
\end{equation}
Under policy \(\pi\), the planned supply to region \(j\) is
\(S_j^-+N_j\hat\mu_j^{\pi}\) and the expected demand \(\lambda_j^\pi\) is
\(\lambda_j(0)\) under AAVR and AACB and \(\lambda_j(z_j^{HM})\) under AAHM. As in \eqref{eq:expected-served-demand}, the planned served demand is
\begin{equation}
a_j^\pi
:=
\min\bigl\{S_j^-+N_j\hat\mu_j^{\pi},\;\lambda_j^\pi\bigr\}.
\label{eq:regional-served-demand}
\end{equation}
Since each driver is offered cashback with probability \(\hat y_j^{CB}\), the
planned cashback cost is defined as \(N_j\hat y_j^{CB}\bar\kappa_j^{CB}\),
where
\begin{equation}
\bar\kappa_j^{CB}
:=
\frac{\sum_{c\in\mathcal C_j^{\mathrm{tag}}}Q_{cj}\nu(c)L_{cj}^{CB}(1,1)}{N_j}
\label{eq:policy-map-expected-cashback}
\end{equation}
is defined as the pool average of the expected cashback cost in
\eqref{eq:centralized-objective}. The planned
regional platform profits are defined as
\begin{equation}
\rho_j^{VR}=r_j^P a_j^{VR},
\qquad
\rho_j^{CB}
=r_j^P a_j^{CB}
-N_j\hat y_j^{CB}\bar\kappa_j^{CB},
\qquad
\rho_j^{HM}
=r_j^P[1+z_j^{HM}]a_j^{HM}.
\label{eq:regional-policy-profits}
\end{equation}
Revenue is earned only on served demand, so planned supply in excess of
the expected demand adds no revenue, while a shortfall forgoes revenue.
Policy Map therefore uses a \emph{matching strategy}, which increases the
intervention of each policy until the planned supply
\(S_j^-+N_j\hat\mu_j^{\pi}\) matches the expected demand
\(\lambda_j^\pi\). The increase stops earlier when every driver in the pool
already receives the intervention, or, under AACB, when the expected
cashback cost per recipient is at least the expected revenue from its
uplift, that is, when \(r_j^P\bar U_j^{CB}\leq\bar\kappa_j^{CB}\). This strategy attains the maximum planned profit \(\rho_j^{\pi\star}\)
of each policy in closed form, summarized in Table~\ref{tab:policy-map}
(\ref{app:policy-ordering-proofs}). Under AAVR, the
recommendation fraction increases until \(S_j^-+N_j\hat\mu_j^{VR}\) reaches
\(\lambda_j(0)\) or every driver in the pool is recommended. Under AACB,
the recommendation fraction is increased first because recommendations incur
no cost, and cashback is offered only if recommending every driver in the
pool still leaves a supply shortfall and the expected revenue from the
additional supply exceeds the expected cashback cost
(\cref{prop:aacb-aavr-ordering}). For given \(S_j^-\) and
pool averages, \cref{prop:aacb-aavr-ordering,prop:aahm-aavr-ordering,prop:aahm-aacb-ordering}
compare the optimized profits of the three policies: \cref{prop:aacb-aavr-ordering,prop:aahm-aavr-ordering}
establish that AACB and AAHM dominate AAVR and identify when they are
equivalent to it, and \cref{prop:aahm-aacb-ordering} gives the condition
under which the preferred policy switches between AAHM and AACB. The
propositions exclude the degenerate case
\(S_j^-+N_j\hat\mu_j^{VR}(1)=0\), in which region \(j\) receives no planned
supply even under full recommendation.

\begin{proposition}[AACB versus AAVR]
\label{prop:aacb-aavr-ordering}
Under the policy-response ordering in \cref{def:policy-response-ordering},
\(\rho_j^{CB\star}\geq\rho_j^{VR\star}\), with strict inequality if and only if
\begin{equation}
r_j^P\bar U_j^{CB}>\bar\kappa_j^{CB}
\quad\text{and}\quad
S_j^-+N_j\hat\mu_j^{VR}(1)<\lambda_j(0).
\label{eq:aacb-aavr-ordering}
\end{equation}
In this case, AACB recommends region \(j\) to every driver in the pool and
offers cashback to the fraction
\(\hat y_j^{CB\star}=\min\{1,(\lambda_j(0)-S_j^--N_j\hat\mu_j^{VR}(1))/(N_j\bar U_j^{CB})\}\);
otherwise, AACB adopts the AAVR decision.
\end{proposition}
\begin{proof}
See \ref{app:proof-aacb-aavr}.
\end{proof}

Under AAHM, when the planned supply is sufficient to serve the expected
demand, the platform profit \(r_j^P[1+z]\lambda_j(z)\) depends only on the
surge level, as the product of the surge-adjusted fare and the expected
demand, and the optimal surge level is defined as its maximizer
\begin{equation}
z_{s,j}
:=
\min\operatorname*{arg\,max}_{z\in\mathcal Z_j}
[1+z]\lambda_j(z).
\label{eq:optimal-surge}
\end{equation}
If full recommendation at \(z_{s,j}\) meets demand, AAHM uses \(z_{s,j}\)
with the smallest recommendation fraction that does so; otherwise, it raises
the surge to the \emph{balancing surge} \(z_{e,j}(N_j)\), the smallest
\(z>z_{s,j}\) at which \(S_j^-+N_j\hat\mu_j^{HM}(1,z)=\lambda_j(z)\), which
exists and is optimal under \cref{asm:surge-demand}
(\ref{app:aahm-solution}). The resulting optimal AAHM surge is denoted by
\(z_j^{HM\star}\).

\begin{proposition}[AAHM versus AAVR]
\label{prop:aahm-aavr-ordering}
Under the policy-response ordering in \cref{def:policy-response-ordering}
and \cref{asm:surge-demand}, \(\rho_j^{HM\star}\geq\rho_j^{VR\star}\), with
equality if and only if \(z_{s,j}=0\) and
\(S_j^-+N_j\hat\mu_j^{VR}(1)\geq\lambda_j(0)\).
\end{proposition}
\begin{proof}
See \ref{app:proof-aahm-aavr}.
\end{proof}

\begin{proposition}[AAHM versus AACB]
\label{prop:aahm-aacb-ordering}
\emergencystretch=2em
Under the policy-response ordering in \cref{def:policy-response-ordering}
and \cref{asm:surge-demand}, suppose that \eqref{eq:aacb-aavr-ordering}
holds, so that AACB offers cashback. Then
\(\rho_j^{HM\star}>\rho_j^{CB\star}\) if and only if
\begin{equation}
\bigl[1+z_j^{HM\star}\bigr]\lambda_j\bigl(z_j^{HM\star}\bigr)
>
\begin{cases}
S_j^-+N_j\hat\mu_j^{CB}(1,1)-\dfrac{N_j\bar\kappa_j^{CB}}{r_j^P},
& \hat y_j^{CB\star}=1,
\\[1.2em]
\lambda_j(0)-\dfrac{\bar\kappa_j^{CB}}{r_j^P\bar U_j^{CB}}
\bigl[\lambda_j(0)-S_j^--N_j\hat\mu_j^{VR}(1)\bigr],
& \hat y_j^{CB\star}<1,
\end{cases}
\label{eq:aahm-aacb-ordering}
\end{equation}
where \(\hat y_j^{CB\star}\) is the cashback fraction in
\cref{prop:aacb-aavr-ordering}.
\end{proposition}
\begin{proof}
See \ref{app:proof-aahm-aacb}.
\end{proof}

By \cref{prop:aacb-aavr-ordering,prop:aahm-aavr-ordering}, AAVR is selected
only when neither cashback nor surge increases the planned profit; otherwise,
the choice between AACB and AAHM is determined by
\cref{prop:aahm-aacb-ordering}.

\subsection{Policy Map Algorithm}
\label{sec:policy-map-algorithm}
Policy Map (Algorithm~\ref{alg:scalable-policy-map}) tags each idle driver
to at most one reachable region, evaluates the optimized profit of each
policy in every region in closed form, and implements the intervention of
the most profitable policy.

\SetKwComment{Comment}{}{}
\begin{algorithm}[p]
\baselineskip=1.0\baselineskip
\caption{Policy Map}
\label{alg:scalable-policy-map}

\KwIn{\(\mathcal C\), \(o_c\), \(\mathcal J\), \(T_{cj}\), \(H\),
\(\lambda_j(z)\), \(\nu(c)\), \(L_{cj}^{BL}\), \(L_{cj}^{CB}(1,1)\),
\(U_{cj}^{VR}\), \(U_{cj}^{CB}\), \(U_{cj}^{HM}(z)\), \(Q_{cj}\),
\(\eta_S\), \(\theta\).}
\KwOut{\(x_{cj}^{\pi}\), \(y_{cj}^{CB}\), \(z_j^{HM}\).}

\Comment{Tag random local drivers up to the region's expected no-surge demand}
\(N_j^{\mathrm{loc}}\leftarrow
\min\bigl(|\{c\in\mathcal C:o_c=j\}|,\lfloor\lambda_j(0)\rfloor\bigr)\);
\(\mathcal C_j^{\mathrm{tag}}\leftarrow N_j^{\mathrm{loc}}\) local drivers, \(j\in\mathcal J\)\;

\Comment{Compute residual demand and fixed quotas for untagged drivers}
\(\lambda_j^{\mathrm{res}}\leftarrow
\lfloor\lambda_j(0)\rfloor-N_j^{\mathrm{loc}}\), \(j\in\mathcal J\);
\(\mathcal C^{\mathrm{res}}\leftarrow\mathcal C\setminus\bigcup_{j}\mathcal C_j^{\mathrm{tag}}\)\;
\(\mathsf{quota}_j\leftarrow
|\mathcal C^{\mathrm{res}}|\lambda_j^{\mathrm{res}}/
\sum_i\lambda_i^{\mathrm{res}}\),
\(\mathsf{count}_j\leftarrow0\), for
\(j:\lambda_j^{\mathrm{res}}>0\)\;

\Comment{Tag remaining drivers in uplift-ordered, distance-discounted priority}
\ForEach{\(c\in\mathcal C^{\mathrm{res}}\), in decreasing order of
\(\max_{j\in\mathcal J_c:\lambda_j^{\mathrm{res}}>0}
U_{cj}^{VR}\)}{
    \If{\(\{j\in\mathcal J_c:
    \lambda_j^{\mathrm{res}}>0\}\neq\varnothing\)}{
        \(j_c^{\mathrm{tag}}\leftarrow
        \displaystyle\operatorname*{arg\,max}_{j\in\mathcal J_c:
        \lambda_j^{\mathrm{res}}>0}
        \bigl(\mathsf{quota}_j-\mathsf{count}_j\bigr)
        U_{cj}^{VR}g_{cj}\)\;
        \(\mathcal C_{j_c^{\mathrm{tag}}}^{\mathrm{tag}}\leftarrow
        \mathcal C_{j_c^{\mathrm{tag}}}^{\mathrm{tag}}\cup\{c\}\)\;
        \(\mathsf{count}_{j_c^{\mathrm{tag}}}
        \leftarrow\mathsf{count}_{j_c^{\mathrm{tag}}}+1\)\;
    }
}

\(N_j\leftarrow|\mathcal C_j^{\mathrm{tag}}|\),
\(j\in\mathcal J\)\;
\Comment{Compute baseline supply}
Compute \(\tilde S_j^0\) from \eqref{eq:ambient-supply},
\(j\in\mathcal J\)\;

\ForEach{\(j:N_j>0\)}{
    \Comment{Aggregate tagged-pool statistics}
    Compute \(\bar L_j^{BL}\), \(\bar U_j^{VR}\),
    \(\bar U_j^{CB}\), \(\bar U_j^{HM}(\cdot)\) from \eqref{eq:pool-averages}
    and \(\bar\kappa_j^{CB}\) from \eqref{eq:policy-map-expected-cashback};
    \(\tilde S_j^-\leftarrow\tilde S_j^0-N_j\bar L_j^{BL}\)\;

    \Comment{Evaluate AAVR, AACB, and AAHM}
    Obtain \((\hat x_j^{\pi\star},\hat y_j^{CB\star},
    z_j^{HM\star},\rho_j^{\pi\star})\), \(\pi\in\Pi\), from
    Table~\ref{tab:policy-map} using \(N_j\), \(\tilde S_j^-\),
    \(\lambda_j(z)\)\;

    \Comment{Select the most profitable policy}
    \(\displaystyle
    \pi_j^\star\leftarrow
    \operatorname*{arg\,max}_{\pi\in\Pi}
    \rho_j^{\pi\star}\),
    breaking ties in the order
    \(\mathrm{AAVR}\succ\mathrm{AACB}\succ\mathrm{AAHM}\)\;

    \Comment{Implement the selected intervention}
    Randomly set \(x_{cj}^{\pi_j^\star}=1\) for
    \(\operatorname{round}(N_j\hat x_j^{\pi_j^\star})\)
    drivers in \(\mathcal C_j^{\mathrm{tag}}\)\;
    \If{\(\pi_j^\star=\mathrm{AACB}\)}{
        Randomly set \(y_{cj}^{CB}=1\) for
        \(\min\{\operatorname{round}(N_j\hat y_j^{CB\star}),
                 \operatorname{round}(N_j\hat x_j^{CB\star})\}\)
        recommended drivers\;
    }
    \If{\(\pi_j^\star=\mathrm{AAHM}\)}{
        Set \(z_j^{HM}\leftarrow z_j^{HM\star}\)\;
    }
}
\Return{\(x_{cj}^{\pi}\), \(y_{cj}^{CB}\), \(z_j^{HM}\)}\;
\end{algorithm}

Policy Map relies on two heuristic components, each controlled by a single
parameter. First, tagging favors nearby regions through the proximity weight
of a reachable region \(j\in\mathcal J_c\) for driver \(c\),
\begin{equation}
g_{cj}
:=
\begin{cases}
1, & j=o_c,\\
\left(1-\dfrac{T_{cj}}{H}\right)^\theta, & j\neq o_c,
\end{cases}
\qquad\theta>0,
\label{eq:inter-region-flow-weight}
\end{equation}
which equals one for the driver's current region and decreases with travel
time to other regions at a rate set by the proximity exponent \(\theta\).
Second, a driver tagged to a region may be recommended that region and, if
the recommendation is viewed, becomes less likely to follow its baseline
preference toward any other region \(\ell\). Policy Map accounts for this
effect by replacing \(S_\ell^0\) in \eqref{eq:baseline-supply} with the
discounted baseline supply
\begin{equation}
\tilde S_\ell^0
=
\sum_{c:\ell\in\mathcal J_c}
\zeta_{c\ell}L_{c\ell}^{BL},
\qquad
\zeta_{c\ell}
=
\begin{cases}
1,
& c\text{ is untagged or tagged to }\ell,\\
1-\eta_S\nu(c),
& c\text{ is tagged to another region},
\end{cases}
\label{eq:ambient-supply}
\end{equation}
where the baseline-supply discount \(\eta_S\in[0,1]\) scales this reduction
with the driver's confidence \(\nu(c)\). Both parameters are
calibrated on demand periods separate from those used in the performance comparisons,
as reported in \ref{app:calibration}.

Algorithm~\ref{alg:scalable-policy-map} proceeds in three stages. First, it
tags drivers to regions. Each region retains a random subset of its own idle
drivers up to its expected no-surge demand (line~1), since these drivers
require no repositioning. The remaining drivers are
tagged one at a time, in decreasing order of recommendation uplift, to the
reachable region that maximizes the product of its unfilled quota, the
recommendation uplift, and the proximity weight (lines~2--8). A driver
with no reachable region of unmet demand remains untagged and receives no
intervention. Second, the algorithm
computes the discounted baseline supply (line~10) and, for each tagged pool,
its average responses and the baseline supply \(\tilde S_j^-\) from
drivers outside the pool (line~12), which replaces \(S_j^-\) in
Table~\ref{tab:policy-map}. Third, it evaluates the three policies of each region in
closed form (line~13), selects the most profitable one (line~14), and
applies its intervention to drivers sampled uniformly from the tagged pool
(lines~15--19).

\paragraph{Complexity}
Tagging requires \(O(|\mathcal C||\mathcal J|)\) time to evaluate the
reachable regions of each driver and \(O(|\mathcal C|\log|\mathcal C|)\)
time to order the remaining drivers by uplift, and the discounted baseline
supply requires \(O(|\mathcal C||\mathcal J|)\) time. The pool statistics,
closed-form decisions, and recipient selection require
\(O(|\mathcal C|+|\mathcal J|)\) time in total, since each driver belongs to
at most one tagged pool, and each bisection iteration for the balancing surge
requires \(O(|\mathcal C|)\) time. With a fixed number of iterations, the
running time per decision period is
\(O(|\mathcal C||\mathcal J|+|\mathcal C|\log|\mathcal C|)\); in the
experiments, Policy Map computes the decisions for \(3{,}000\) drivers and
\(66\) regions in about \(0.1\) seconds.

\section{Numerical Simulation}
\label{sec:numerical-simulation}

This section evaluates the performance of \emph{Policy Map} through four case studies.
Case Study I compares the \emph{Centralized Model} \eqref{eq:centralized-model} with \emph{Policy Map} (\cref{alg:scalable-policy-map}) on the performance metrics and computation time, the primary bottleneck of the \emph{Centralized Model}.
Case Study II examines how the policies selected by \emph{Policy Map} depend on the surge sensitivity of demand.
Case Study III evaluates \emph{Policy Map} in a full-scale dynamic simulation against state-of-the-art baselines.
Case Study IV tests the robustness of \emph{Policy Map} to the distributions of the driver-behavior inputs and to estimation errors in these inputs.

We first introduce the baseline methods, performance metrics, and simulation setup.
\subsection{Experimental Setup}
\label{sec:baselines-metrics}

\subsubsection{Baseline Methods}
\label{sec:methods-compared}

The proposed approach is evaluated against the following baseline methods:

\begin{enumerate}
  \item \emph{Rebalancing.} The matching-based rebalancing formulation of
  \citet{lindstroem2025taxi}, which assigns idle drivers to regions by
  minimizing repositioning distance while penalizing uncovered demand,
  without pricing or incentives.

  \item \emph{Joint Pricing and Rebalancing (JPR).} The joint pricing and
  fleet-management model of \citet{turan2020dynamic} for non-electric
  fleets, converted to driver-level assignments.

  \item \emph{Preference.} No intervention; drivers reposition according to
  their baseline preferences.
\end{enumerate}

\subsubsection{Performance Metrics}
\label{sec:performance-metrics}

The case studies report six metrics, each computed in every decision period and averaged over the horizon, except fleet confidence, reported at the final period.

\begin{itemize}
  \item \emph{Platform profit} is what the platform earns from served requests, including surge revenue, deducting any cashback paid to drivers.
  \item \emph{Driver profit} is the average driver earnings from completed trips and cashback received from the platform, deducting the rebalancing costs.
  \item \emph{Allocation rate} is the fraction of baseline passenger demand, before any surge-induced reduction, that is matched to a driver.
  \item \emph{Waiting time} is the mean delay per unit of baseline demand:
  a served request incurs the assigned driver's travel time, and each unit of unserved demand,
  including demand suppressed by surge, incurs the decision-period duration
  \(H=5\) minutes.
  \item \emph{Fleet confidence} is the fleet average of the viewing probability \(\nu(c,k)\), which evolves with the outcomes of followed recommendations~\citep{josang2002beta}.
  \item \emph{Computation time} is the wall-clock time per decision period on the same hardware.
\end{itemize}

\subsubsection{Simulation Setup}
\label{sec:sim-setup}

\paragraph{Network, prices, and demand}
All case studies use the New York City taxi data
of \citet{donovan2014new}. Following \citet{brar2021dynamic}, Manhattan is
partitioned into $66$ regions, the center of each region is determined by
k-means clustering, and the inter-region distances are the lengths of the
shortest road-network routes between the centers, computed with Dijkstra's
algorithm. Travel times are computed from these distances at $30$~km/h. The fare of a trip between two regions is the metered fare of New York City taxis for the distance between their centers, an initial charge of \$3.00 plus
\$0.70 per 1/5 mile, excluding surcharges and time-based
charges~\citep{tlc_fare}. The fare of region \(j\) is the average of these fares over all destination regions, and \(r_j^P(k)\) and \(r_j^D(k)\) are its platform and driver shares of \(20\%\) and \(80\%\), respectively. The rebalancing cost is the fuel
cost of the Nissan NV200 NYC Taxi, with a fuel economy of $24$ miles per
gallon~\citep{fueleconomy_nv200}, at the 2025 average retail price of
regular gasoline in New York City of \$2.98 per
gallon~\citep{eia_nyc_gasoline}, that is, \$0.077 per km. Expected demand follows the linear model
$\lambda_j(k,z)=\lambda_j(k,0)\max\{0,1-m_jz\}$, which arises under uniformly distributed willingness to pay~\citep{bimpikis2019spatial,turan2020dynamic}; the region-specific sensitivity $m_j>0$ captures heterogeneous responses to surge~\citep{cohen2016using}, and the optimal surge level \eqref{eq:optimal-surge} is $z_{s,j}=\max\{0,(1-m_j)/(2m_j)\}$. Driver behavior is specified by four inputs:\label{sec:case2-input-distributions}

\begin{enumerate}[label=\roman*)]

\item \emph{Baseline preference distribution} (\(L_{cj}^{BL}(k)\)). Each driver's preference vector over
\(\mathcal J_c(k)\) is drawn independently from a Dirichlet distribution,
which is widely used to model individual choice probabilities that vary
across a population~\citep{goodhardt1984dirichlet}.

\item \emph{Compliance response distribution} (\(L_{cj}^{VR}(1;k)\),
\(L_{cj}^{CB}(1,1;k)\)). Each driver's response levels are drawn
independently from uniform distributions on their admissible intervals,
\begin{equation}
L_{cj}^{VR}(1;k)
\sim
\mathrm{Uniform}
\bigl[L_{cj}^{BL}(k),1\bigr],
\qquad
L_{cj}^{CB}(1,1;k)
\sim
\mathrm{Uniform}
\bigl[L_{cj}^{VR}(1;k),1\bigr],
\label{eq:compliance-levels}
\end{equation}
since the uniform distribution maximizes entropy on a bounded
interval~\citep[Example~12.2.4]{cover2006elements} and is therefore the
least biased choice when only the bounds of a probability are
known~\citep{jaynes1957information}. The
nested intervals ensure that
\(L_{cj}^{CB}(1,1;k)\geq L_{cj}^{VR}(1;k)\geq L_{cj}^{BL}(k)\)
as \cref{def:policy-response-ordering} requires.

\item \emph{Nontarget response distribution}
(\(F_{c\ell}^{\pi}(u_c^\pi(k),L_{cj}^{BL}(k))\)). The preference mass not
assigned to the recommended region \(j\) is
redistributed over the nontarget regions in proportion to their baseline
probabilities,
\[
F_{c\ell}^{\pi}\bigl(u_c^\pi(k),L_{cj}^{BL}(k)\bigr)
=
\bigl[1-L_{cj}^{\pi}\bigl(u_{cj}^{\pi}(k);k\bigr)\bigr]
\frac{L_{c\ell}^{BL}(k)}{1-L_{cj}^{BL}(k)},
\qquad
\ell\neq j,
\]
which satisfies \eqref{eq:non-target-probability-normalization}. For each
driver, the ratio of the probabilities of any two nontarget regions is
therefore unaffected by the intervention on region \(j\), which is the
independence from irrelevant alternatives
property~\citep[Section~5.3]{ben1985discrete}.

\item \emph{AAHM response distribution} (\(L_{cj}^{HM}(1,z;k)\)). The
target-region response under surge is constructed from the cashback response. Reimbursing the rebalancing cost \(Q_{cj}(k)\) raises the
target-region probability from \(L_{cj}^{VR}(1;k)\) to
\(L_{cj}^{CB}(1,1;k)\), so the response per dollar of incentive is
\begin{equation}
\frac{L_{cj}^{CB}(1,1;k)-L_{cj}^{VR}(1;k)}{Q_{cj}(k)},
\label{eq:cb-response-per-dollar}
\end{equation}
and a surge
level \(z\) raises the driver's earnings per trip in region \(j\) by
\(r_j^D(k)z\). Converting these earnings at the rate
\eqref{eq:cb-response-per-dollar}, scaled by
\(\chi>0\), and capping the probability at one gives
\begin{equation}
L_{cj}^{HM}(1,z;k)
:=
\min\left\{
1,\;
L_{cj}^{VR}(1;k)
+
\chi\,
\frac{r_j^D(k)z}{Q_{cj}(k)}
\bigl[
L_{cj}^{CB}(1,1;k)-L_{cj}^{VR}(1;k)
\bigr]
\right\},
\label{eq:hm-response-level}
\end{equation}
where \(\chi\) scales the response to surge earnings relative to cashback.
We use \(\chi=1\), so
that one dollar of surge earnings is as effective as one dollar of
cashback. The
response \eqref{eq:hm-response-level} equals \(L_{cj}^{VR}(1;k)\) at
\(z=0\) and is nondecreasing in \(z\), consistent with
\cref{def:policy-response-ordering}.

\end{enumerate}
\begin{remark}
Policy Map is not restricted to these distributions, as it takes the baseline preferences, response levels, and confidence of each driver as inputs, whatever distributions generate them. Case Study IV evaluates it under alternative distributions and estimation errors.
\end{remark}

\paragraph{Computational environment}
All experiments ran on a MacBook Pro (Apple M1 Pro, eight cores, 16~GB of
memory, macOS~12.5) with Python~3.9.13 and Gurobi~10.0.2.

\paragraph{Parameter calibration}
Policy Map uses the baseline-supply discount
\(\eta_S=0.75\) in \eqref{eq:ambient-supply} and the proximity exponent \(\theta=0.1\) in \eqref{eq:inter-region-flow-weight}. These values
maximize Policy Map's mean platform profit over the grid
\(\eta_S\in\{0,0.25,0.5,0.75,1\}\) and \(\theta\in\{0.1,0.3,0.5,1\}\) on
\(50\) high-demand periods separate from those of Case Studies I, III, and IV
(\cref{tab:calibration} in \ref{app:calibration}).

\subsection{Case Study I: Policy Map versus the Centralized Model}
\label{sec:case1}

This case study compares \emph{Policy Map} (\cref{alg:scalable-policy-map}) with the \emph{Centralized Model} (\ref{eq:centralized-model}). Both are evaluated with the same driver-response and passenger-allocation simulation, and the metrics are measured from realized outcomes rather than objective values.

\emph{Setup.} Both approaches are evaluated with a fleet of $3{,}000$ drivers over the $66$ regions of Manhattan in a high-demand decision period of duration $H=5$ minutes, over $10$ independently drawn driver populations with confidence drawn from Uniform$[0,1]$ and the demand and driver behavior of \cref{sec:sim-setup}, with $m_j\sim\mathrm{Uniform}[1/3,6]$ drawn once per region; for each population, the driver responses, the passenger arrivals, and the random tagging and selection of drivers in Policy Map are sampled independently. Platform revenue and driver response are nonlinear in the AAHM surge level, so the continuous surge decision $z_j^{HM}(k)\in[0,\bar z_j]$ of the Centralized Model is discretized onto a grid of $G$ points, which replaces it with a one-hot grid-point selector and adds a grid index to each region's AAHM recommendations; this discretization accounts for most of the model's binary variables. We use $G=6$ equally spaced surge levels. The Centralized Model is solved with Gurobi (\texttt{Method=1}, \texttt{MIPFocus=1}) under a one-hour time limit; the resulting program has, on average, approximately $456{,}000$ constraints, $272{,}000$ binary variables, and $4.45$ million nonzeros, and is solved to a relative MIP gap below $0.01\%$ for every population.

\begin{figure}[tbh]
  \centering
  \begin{minipage}[c]{0.72\linewidth}
    \centering
    \captionof{table}{Performance of Policy Map and the Centralized
    Model for a fleet of $3{,}000$ drivers (mean $\pm$ standard deviation
    over $10$ driver populations).}
    \label{tab:case1-comparison}
    \scriptsize
    \setlength{\tabcolsep}{2.5pt}
    \begin{tabular}{lrrr}
      \toprule
      Metric & Centralized & Policy Map & \% diff. \\
      \midrule
      Platform profit (\$) & $6398.71\pm50.08$ & $6142.43\pm59.45$ & $(4.18\pm1.03)\%$ \\
      Driver profit (\$/driver) & $8.418\pm0.062$ & $8.086\pm0.079$ & $(4.11\pm1.07)\%$ \\
      Allocation rate & $0.937\pm0.008$ & $0.885\pm0.010$ & $(5.96\pm0.99)\%$ \\
      Waiting time (min) & $3.207\pm0.033$ & $2.756\pm0.035$ & $(16.37\pm1.81)\%$ \\
      Computation time (s) & $864.46\pm349.95$ & $0.092\pm0.002$ & $9{,}432\times$ \\
      \bottomrule
    \end{tabular}

    \vspace{3pt}
    \parbox{0.95\linewidth}{\scriptsize \% diff.\ $=$ (Centralized $-$
    Policy Map)/Policy Map, computed for each population; the computation-time
    ratio is the mean over populations. Lower waiting and computation times
    are better.}
  \end{minipage}\hfill
  \begin{minipage}[c]{0.26\linewidth}
    \centering
    \includegraphics[width=\linewidth]{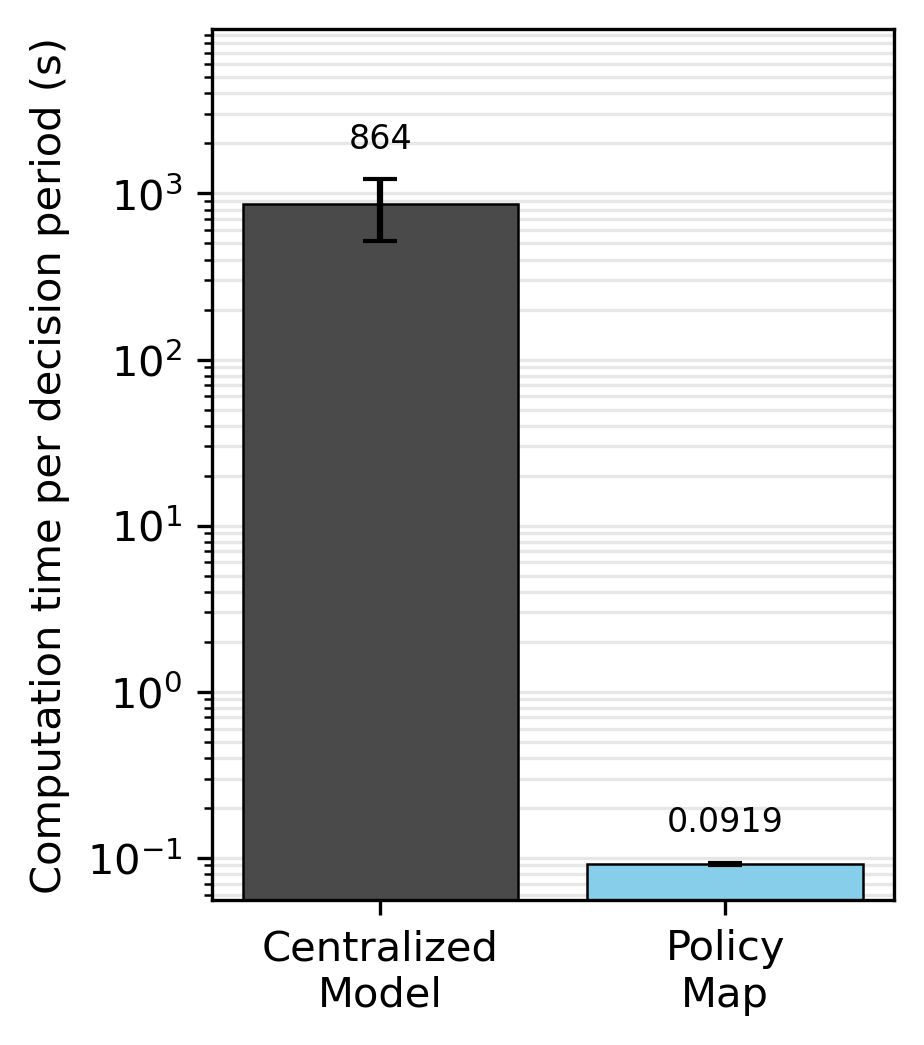}
    \captionof{figure}{Computation time per decision period (log scale).}
    \label{fig:case1-solve-time}
  \end{minipage}
\end{figure}

\emph{Performance.} As expected, the Centralized Model outperforms Policy Map by $4.18\%$ in platform profit, $4.11\%$ in driver profit, and $5.96\%$ in allocation rate on average (Table~\ref{tab:case1-comparison}), with platform-profit differences ranging from $2.00\%$ to $5.66\%$ across the populations. Policy Map attains a lower waiting time because its tagging favors nearby drivers through the proximity weight in \eqref{eq:inter-region-flow-weight}. However, its computation time is prohibitive for real-time use (\cref{fig:case1-solve-time}): it requires $864$ seconds per decision period on average ($517$ to $1{,}693$ seconds across populations), far exceeding the period duration $H$, whereas Policy Map requires $0.09$ seconds. Policy Map thus trades a modest loss in performance for decisions computed well within each decision period, which makes it suitable for real-time operation of a city-scale fleet. The next case study examines how the selected policies vary with surge sensitivity.

\subsection{Case Study II: Policy Proportions}
\label{sec:case-policy}

This case study relates the selected policies to the surge sensitivity
of demand. Policy Map is applied in the $50$ high-demand calibration
periods of \ref{app:calibration}, each with an independently drawn population of
$3{,}000$ drivers with confidence drawn from Uniform\([0,1]\), with
$m_j$ set to the same value in all regions and varied from $0.25$ to $20$.

\begin{figure}[tbh]
  \centering
  \includegraphics[width=0.85\linewidth]{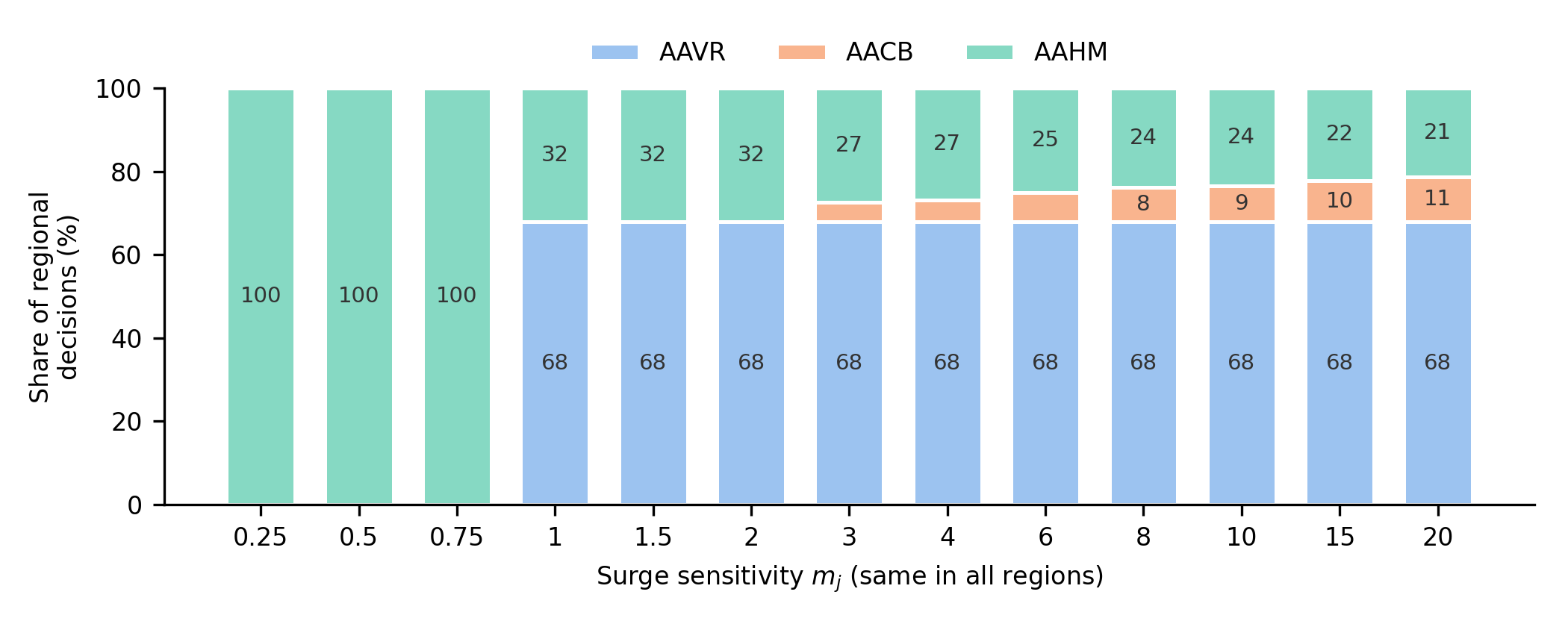}
  \caption{Share of Policy Map's regional decisions per policy versus the
  surge sensitivity $m_j$ over $50$ periods.}
  \label{fig:case-policy}
\end{figure}

\emph{Results.} \Cref{fig:case-policy} shows three regimes. For $m_j<1$,
surge increases revenue, so $z_{s,j}>0$ and AAHM strictly dominates AAVR by
\cref{prop:aahm-aavr-ordering}, and the share of AAHM drops sharply at
$m_j=1$. For $m_j\geq1$, $z_{s,j}=0$, and
full recommendation meets the expected demand in $68\%$ of the decisions,
in which the three policies attain the same planned profit and AAVR is
selected as the default policy
(\cref{prop:aacb-aavr-ordering,prop:aahm-aavr-ordering}). In the remaining
decisions, the supply shortage makes both AACB and AAHM more profitable
than AAVR, because the cashback activation condition
$r_j^P\bar U_j^{CB}>\bar\kappa_j^{CB}$ holds in all of them, and
\cref{prop:aahm-aacb-ordering} selects between the two. For
$1\leq m_j\leq2$, AAHM, which applies the balancing surge
$z_{e,j}(N_j)>z_{s,j}$, is selected in all of them. As $m_j$ increases
beyond $2$, a surge suppresses demand more quickly, and AACB is selected in
a growing share of the decisions, from $4.6\%$ at $m_j=3$ to $10.7\%$ at
$m_j=20$. Each policy is thus
selected in some regime. The next case study evaluates Policy Map
against the baselines over a long sequence of periods with evolving
driver confidence.

\subsection{Case Study III: Full-Scale Dynamic Simulation}
\label{sec:case2}

We now evaluate Policy Map against \emph{Rebalancing}, \emph{Joint Pricing and Rebalancing (JPR)}, and \emph{Preference} over a long sequence of demand scenarios in which driver confidence evolves.

\emph{Setup.} We evaluate a fleet of $3{,}000$ drivers over $66$ regions of
Manhattan across $600$ five-minute demand scenarios sampled from the
high-demand periods of the data. In each decision period \(k\), the location, baseline preferences \(L_{cj}^{BL}(k)\), and
response levels \(L_{cj}^{VR}(1;k)\) and \(L_{cj}^{CB}(1,1;k)\) of each driver
are sampled independently, whereas the confidence \(\nu(c,k)\) of each driver carries
over from one period to the next and evolves with the outcomes of each
method's interventions. The initial confidence \(\nu(c,0)\) of each driver
is drawn from Uniform\([0,1]\) and evolves
according to the beta reputation system~\citep{josang2002beta}, updated
with each driver's realized passenger-allocation outcomes after viewing
and following a recommendation. Demand and driver behavior follow \cref{sec:sim-setup}, with $m_j\sim\mathrm{Uniform}[1/3,6]$ drawn once per region, a range covering the three regimes of \cref{fig:case-policy}.

\begin{figure}[htbp]
  \centering
  \includegraphics[width=0.9\linewidth]{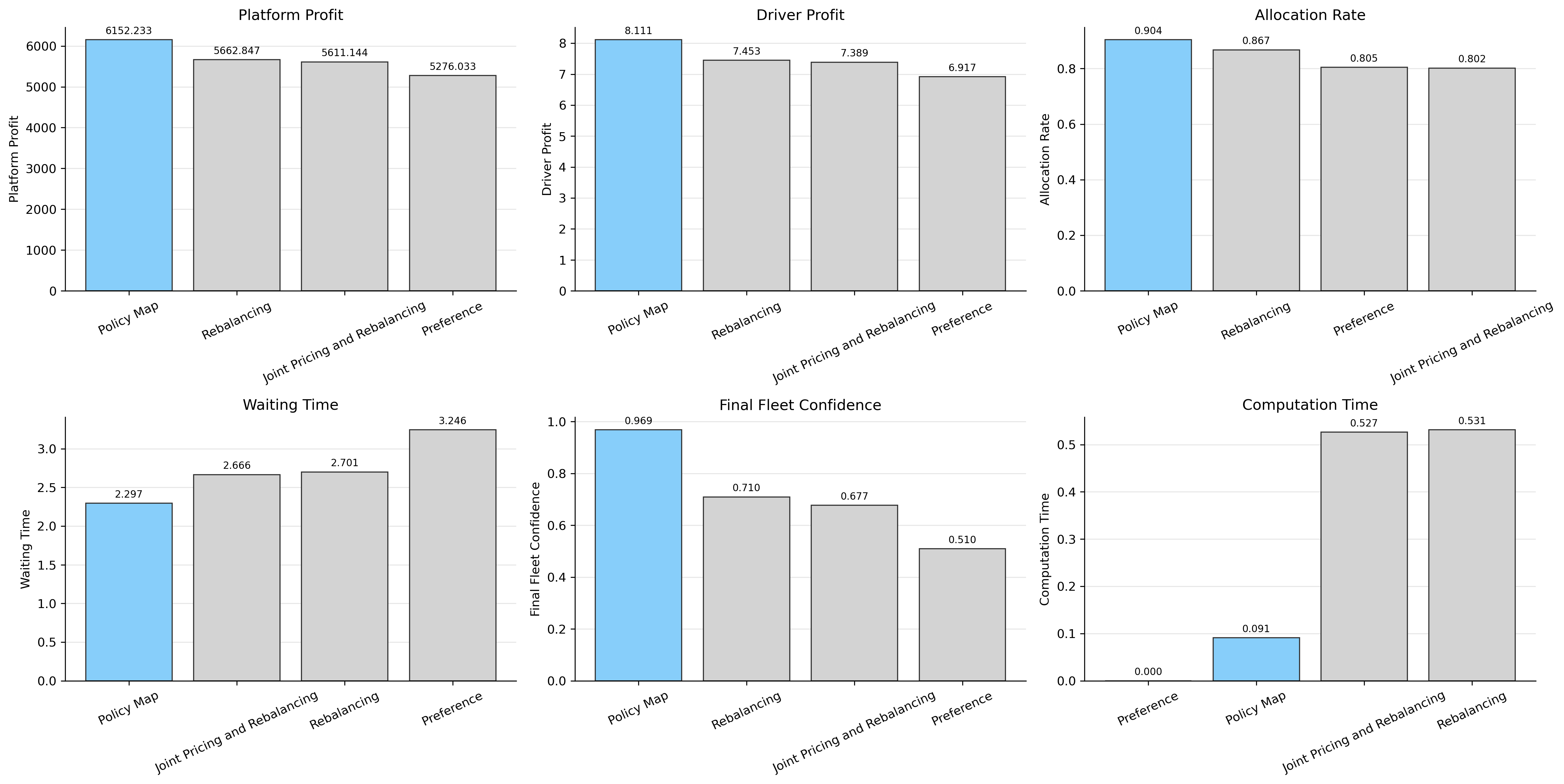}
  \caption{Method ranking on each of the six metrics of
  Table~\ref{tab:case2-comparison}, mean over $600$ periods.}
  \label{fig:case2-ranking}
\end{figure}

\emph{Performance comparison.} Table~\ref{tab:case2-comparison} reports
the performance of Policy Map and its improvement over the three baselines
on the performance metrics of \cref{sec:performance-metrics}, and
\cref{fig:case2-ranking} compares the absolute values of all four methods.
Relative to JPR, Rebalancing, and Preference, Policy Map increases platform
profit by
$9.75\%$, $8.70\%$, and $16.87\%$, increases driver profit by $9.88\%$,
$8.88\%$, and $17.54\%$, increases the allocation rate by $12.88\%$,
$4.13\%$, and $12.43\%$, and reduces the waiting time by $13.89\%$,
$14.81\%$, and $29.32\%$, respectively. The smallest improvement occurs in
the allocation rate relative to Rebalancing, because the matching
objective of Rebalancing prioritizes demand coverage, whereas Policy Map
maximizes platform profit. These improvements result from the regional
selection of interventions: across all periods and regions, Policy Map
selects AAVR in $49.7\%$, AAHM in $45.5\%$, and AACB in $4.8\%$ of the
regional decisions. All $10$ regions with $m_j<1$ select AAHM in every
period, because $z_{s,j}>0$ in these regions and AAHM therefore strictly
dominates AAVR by \cref{prop:aahm-aavr-ordering}, whereas in the remaining
$56$ regions, where $z_{s,j}=0$, AAVR is selected in
$59.1\%$ of the decisions, and the remaining
decisions are divided between AAHM ($35.2\%$) and AACB ($5.7\%$) according
to \cref{prop:aahm-aacb-ordering}. From the same
initial confidence, the final fleet confidence
reaches $0.969$ under Policy Map, compared with $0.677$ under JPR and
$0.710$ under Rebalancing, while it remains at $0.510$ under Preference,
which issues no recommendations and thus never updates confidence. The higher confidence under Policy Map
indicates that drivers who follow its recommendations are allocated
more often than under the baselines. Finally, Policy Map
needs $0.091$ seconds per period, $76.41\%$
and $82.47\%$ less than JPR and Rebalancing. Their per-period distributions are shown in
\cref{fig:case2-improvement-distributions}.

\begin{table}[htbp]
  \centering
  \caption{Performance of Policy Map over $600$ periods with $3{,}000$
  drivers and its improvement over each baseline (mean $\pm$ standard
  deviation over periods). Fleet confidence is compared at the final
  period.}
  \label{tab:case2-comparison}
  \scriptsize
  \setlength{\tabcolsep}{4pt}
  \begin{tabular}{lrrrr}
    \toprule
    & & \multicolumn{3}{c}{Improvement of Policy Map} \\
    \cmidrule(l){3-5}
    Metric & Policy Map & vs.\ JPR & vs.\ Rebalancing & vs.\ Preference \\
    \midrule
    Platform profit (\$) & 6152.23 & $(9.75\pm2.54)\%$ & $(8.70\pm1.71)\%$ & $(16.87\pm4.50)\%$ \\
    Driver profit (\$/driver) & 8.111 & $(9.88\pm2.54)\%$ & $(8.88\pm1.73)\%$ & $(17.54\pm4.57)\%$ \\
    Allocation rate & 0.904 & $(12.88\pm2.92)\%$ & $(4.13\pm1.89)\%$ & $(12.43\pm2.96)\%$ \\
    Waiting time (min) & 2.297 & $(13.89\pm4.45)\%$ & $(14.81\pm4.51)\%$ & $(29.32\pm4.65)\%$ \\
    Fleet confidence & 0.969 & $42.99\%$ & $36.51\%$ & $90.03\%$ \\
    Computation time (s) & 0.091 & $(76.41\pm8.67)\%$ & $(82.47\pm2.04)\%$ & -- \\
    \bottomrule
  \end{tabular}
\end{table}

\subsection{Case Study IV: Sensitivity Analysis}
\label{sec:case3}

This case study examines the sensitivity of the results of Case Study III
to the input distributions and their robustness to estimation errors in the
driver-level inputs.

\emph{Design.}
We consider four sensitivity families based on the driver-behavior specifications of \cref{sec:sim-setup}. Within each family, one specification is varied while the remaining specifications are held fixed. Each of the resulting \(17\) variants is evaluated in the dynamic simulation of Case Study III, over the same \(600\) periods and with confidence evolving across periods, so that the variant with all specifications of \cref{sec:sim-setup} reproduces Case Study III.
\begin{itemize}

\item \emph{Baseline Preference Distribution.}
We consider five variants of the baseline preference distribution: i) \emph{Dirichlet}, with dispersed preferences; ii) \emph{Stay}, in which drivers stay in their current region without intervention; iii) \emph{Bimodal}, with two dominant destinations, the current region and one other; iv) \emph{Distance Kernel}, favoring nearby regions; and v) \emph{Stay--Dirichlet}, in which half of the drivers follow \emph{Stay} and the other half \emph{Dirichlet}.

\item \emph{Compliance Response Distribution.}
We consider five variants of the compliance response distribution,
drawing the relative position of each response level in
\eqref{eq:compliance-levels} from i) \emph{Uniform}\([0,1]\),
as in Case Study III;
ii) \emph{Reluctant} Beta\((2,5)\), biased toward the lower bounds;
iii) \emph{Eager} Beta\((5,2)\), biased toward one; iv) \emph{Moderate}
Beta\((2,2)\), concentrated near the middle; and v) \emph{Polarized}
Beta\((0.5,0.5)\), concentrated near both ends.

\item \emph{Nontarget Response Distribution.}
We consider four variants that distribute the remaining probability among
the reachable nontarget regions: i) \emph{Proportional}, in proportion to
the baseline preferences; ii) \emph{Uniform}, equally among all reachable
regions; iii) \emph{Nearest Alternative}, to the region closest to the
driver's current region; and iv) \emph{Distance Weighted}, with weights
that decay exponentially with distance at a scale of \(2.5\) km.

\item \emph{AAHM Response Distribution.}
We consider three AAHM response variants \eqref{eq:hm-response-level}: i) \emph{Exact}, with \(\chi=1\), valuing surge earnings and cashback equally; ii) \emph{Discounted}, with \(\chi=0.5\), favoring cashback; and iii) \emph{Preferential}, with \(\chi=1.5\), favoring surge earnings.

\end{itemize}

\begin{table}[htbp]
  \centering
  \caption{Improvement of Policy Map over each baseline in Case Study IV
  (mean $\pm$ standard deviation over the periods of all variants of each
  sensitivity family).}
  \label{tab:case3-results}
  \scriptsize
  \renewcommand{\arraystretch}{0.85}
  \setlength{\tabcolsep}{4pt}
  \begin{tabular}{@{}llrrr@{}}
    \toprule
    Family & Metric & vs.\ JPR & vs.\ Rebalancing & vs.\ Preference \\
    \midrule
    \multirow{4}{*}{Baseline Preference Distribution} & Platform profit & $(9.52\pm2.50)\%$ & $(9.14\pm1.86)\%$ & $(17.31\pm4.47)\%$ \\
     & Driver profit & $(9.56\pm2.50)\%$ & $(9.25\pm1.87)\%$ & $(17.63\pm4.51)\%$ \\
     & Allocation rate & $(12.09\pm2.78)\%$ & $(4.11\pm1.99)\%$ & $(12.41\pm2.88)\%$ \\
     & Waiting time & $(10.46\pm4.07)\%$ & $(9.78\pm5.19)\%$ & $(18.30\pm8.38)\%$ \\
    \addlinespace[2pt]
    \multirow{4}{*}{Compliance Response Distribution} & Platform profit & $(9.69\pm2.68)\%$ & $(8.64\pm2.60)\%$ & $(16.79\pm4.53)\%$ \\
     & Driver profit & $(9.81\pm2.71)\%$ & $(8.82\pm2.69)\%$ & $(17.45\pm4.62)\%$ \\
     & Allocation rate & $(12.76\pm3.03)\%$ & $(4.01\pm2.59)\%$ & $(12.29\pm3.04)\%$ \\
     & Waiting time & $(13.97\pm6.39)\%$ & $(14.79\pm6.41)\%$ & $(29.40\pm4.71)\%$ \\
    \addlinespace[2pt]
    \multirow{4}{*}{Nontarget Response Distribution} & Platform profit & $(10.12\pm2.64)\%$ & $(8.98\pm1.91)\%$ & $(16.21\pm4.64)\%$ \\
     & Driver profit & $(10.21\pm2.62)\%$ & $(9.12\pm1.90)\%$ & $(16.90\pm4.71)\%$ \\
     & Allocation rate & $(13.25\pm3.03)\%$ & $(4.38\pm2.11)\%$ & $(11.76\pm3.19)\%$ \\
     & Waiting time & $(13.22\pm4.47)\%$ & $(13.43\pm4.83)\%$ & $(30.72\pm5.19)\%$ \\
    \addlinespace[2pt]
    \multirow{4}{*}{AAHM Response Distribution} & Platform profit & $(9.69\pm2.56)\%$ & $(8.64\pm1.74)\%$ & $(16.81\pm4.51)\%$ \\
     & Driver profit & $(9.83\pm2.55)\%$ & $(8.84\pm1.76)\%$ & $(17.49\pm4.59)\%$ \\
     & Allocation rate & $(12.81\pm2.92)\%$ & $(4.06\pm1.92)\%$ & $(12.35\pm2.98)\%$ \\
     & Waiting time & $(13.79\pm4.39)\%$ & $(14.71\pm4.47)\%$ & $(29.24\pm4.59)\%$ \\
    \bottomrule
  \end{tabular}
\end{table}

\emph{Results.} Table~\ref{tab:case3-results} reports the improvement of
Policy Map over the \(600\) periods of the variants of each family. Policy
Map improves platform profit and driver profit over every baseline in every
period of all \(17\) variants, with mean platform-profit improvements ranging
from \(8.65\%\) to \(11.25\%\) over JPR, from \(5.94\%\) to \(11.38\%\) over
Rebalancing, and from \(14.34\%\) to \(17.88\%\) over Preference, compared
with \(9.75\%\), \(8.70\%\), and \(16.87\%\) in Case Study III. Policy Map also
attains the highest final fleet confidence in every variant, between
\(0.95\) and \(0.97\), compared with at most \(0.71\) under the baselines. The
allocation rate improves over JPR and Preference in every period and over
Rebalancing in \(96.1\%\) of the periods. The smallest improvements occur
under the \emph{Eager} variant, in which the response levels lie close to
one, so that recommendations alone already induce most of the repositioning
and cashback and surge add little; even then, Policy Map improves platform
profit over Rebalancing by \(5.94\%\). Waiting time improves on average in
every variant, although it exceeds that of JPR in \(0.6\%\) and that of
Rebalancing in \(1.5\%\) of the periods, mostly under the \emph{Stay} and
\emph{Eager} variants, because Policy Map maximizes platform profit without
penalizing repositioning time.

\emph{Estimation error.}
We test the robustness of Policy Map to estimation errors in the
driver-level inputs of \cref{sec:sim-setup}: the baseline preferences
\(L_{cj}^{BL}(k)\), the response levels \(L_{cj}^{VR}(1;k)\) and
\(L_{cj}^{CB}(1,1;k)\), the AAHM response parameter \(\chi\), and the
confidence \(\nu(c,k)\). All methods plan with the nominal values of these
inputs, whereas the actual values governing the driver responses are the
nominal values multiplied by an independent noise factor
\(\epsilon\sim\mathrm{LogNormal}(0,0.2^2)\), an error of about \(20\%\) in either
direction, with probabilities capped at one. We perturb each input
separately and all four together. Each variant is evaluated in the setting
of Case Study III, with noise redrawn every period and shared by all methods.

\begin{table}[htbp]
  \centering
  \caption{Improvement of Policy Map over each baseline under estimation
  error in Case Study IV (mean $\pm$ standard deviation over the $600$
  periods of each variant).}
  \label{tab:case3-noise}
  \scriptsize
  \renewcommand{\arraystretch}{0.85}
  \setlength{\tabcolsep}{4pt}
  \begin{tabular}{@{}llrrr@{}}
    \toprule
    Perturbed input & Metric & vs.\ JPR & vs.\ Rebalancing & vs.\ Preference \\
    \midrule
    \multirow{4}{*}{Baseline Preference} & Platform profit & $(9.75\pm2.55)\%$ & $(8.67\pm1.76)\%$ & $(16.94\pm4.61)\%$ \\
     & Driver profit & $(9.87\pm2.55)\%$ & $(8.85\pm1.78)\%$ & $(17.61\pm4.69)\%$ \\
     & Allocation rate & $(12.88\pm2.94)\%$ & $(4.10\pm1.94)\%$ & $(12.50\pm3.08)\%$ \\
     & Waiting time & $(13.94\pm4.42)\%$ & $(14.84\pm4.52)\%$ & $(29.35\pm4.61)\%$ \\
    \addlinespace[2pt]
    \multirow{4}{*}{Response Levels} & Platform profit & $(9.72\pm2.56)\%$ & $(8.69\pm1.75)\%$ & $(16.87\pm4.50)\%$ \\
     & Driver profit & $(9.85\pm2.56)\%$ & $(8.88\pm1.77)\%$ & $(17.53\pm4.58)\%$ \\
     & Allocation rate & $(12.85\pm2.92)\%$ & $(4.11\pm1.93)\%$ & $(12.42\pm2.97)\%$ \\
     & Waiting time & $(13.79\pm4.42)\%$ & $(14.75\pm4.52)\%$ & $(29.27\pm4.60)\%$ \\
    \addlinespace[2pt]
    \multirow{4}{*}{AAHM Response} & Platform profit & $(9.75\pm2.54)\%$ & $(8.70\pm1.71)\%$ & $(16.88\pm4.48)\%$ \\
     & Driver profit & $(9.88\pm2.54)\%$ & $(8.89\pm1.72)\%$ & $(17.54\pm4.56)\%$ \\
     & Allocation rate & $(12.89\pm2.91)\%$ & $(4.13\pm1.90)\%$ & $(12.43\pm2.94)\%$ \\
     & Waiting time & $(13.90\pm4.38)\%$ & $(14.83\pm4.42)\%$ & $(29.33\pm4.60)\%$ \\
    \addlinespace[2pt]
    \multirow{4}{*}{Confidence} & Platform profit & $(9.40\pm2.49)\%$ & $(8.33\pm1.70)\%$ & $(16.58\pm4.43)\%$ \\
     & Driver profit & $(9.50\pm2.49)\%$ & $(8.49\pm1.72)\%$ & $(17.22\pm4.51)\%$ \\
     & Allocation rate & $(12.53\pm2.89)\%$ & $(3.77\pm1.93)\%$ & $(12.15\pm2.92)\%$ \\
     & Waiting time & $(12.07\pm4.07)\%$ & $(13.06\pm4.27)\%$ & $(28.01\pm4.32)\%$ \\
    \addlinespace[2pt]
    \multirow{4}{*}{All Inputs} & Platform profit & $(9.38\pm2.44)\%$ & $(8.29\pm1.68)\%$ & $(16.60\pm4.41)\%$ \\
     & Driver profit & $(9.48\pm2.44)\%$ & $(8.44\pm1.70)\%$ & $(17.24\pm4.49)\%$ \\
     & Allocation rate & $(12.51\pm2.81)\%$ & $(3.73\pm1.92)\%$ & $(12.16\pm2.90)\%$ \\
     & Waiting time & $(12.01\pm4.03)\%$ & $(12.96\pm4.29)\%$ & $(27.93\pm4.26)\%$ \\
    \bottomrule
  \end{tabular}
\end{table}

\emph{Results.} Table~\ref{tab:case3-noise} reports the improvement of
Policy Map under each variant. Policy Map improves platform profit and driver
profit over every baseline in every period of all five variants. The mean
platform-profit improvement ranges from \(9.38\%\) to \(9.75\%\) over JPR,
from \(8.29\%\) to \(8.70\%\) over Rebalancing, and from \(16.58\%\) to
\(16.94\%\) over Preference, compared with \(9.75\%\), \(8.70\%\), and
\(16.87\%\) without perturbation. Errors in the baseline preferences, response
levels, and AAHM response leave the platform profit of Policy Map
essentially unchanged, since they are independent across drivers and
largely cancel within each tagged pool. Errors in the confidence, which
Policy Map uses to plan the supply of each pool, reduce its platform profit
by only \(0.25\%\) alone and \(0.28\%\) with all inputs perturbed.

\section{Conclusion}
\label{sec:conc}

This paper studied the adherence-aware policy selection problem, in which
a ride-hailing platform selects a policy for each region, namely AAVR,
AACB, or AAHM, and determines the intervention offered to each idle driver
under uncertain and evolving adherence. The Centralized Model formulates
this problem exactly but is intractable in real time for a city-scale
fleet. Policy Map selects policies and interventions jointly within real-time
limits: it decomposes the problem
into regional decisions by tagging each idle driver to a reachable region
and selects the policy of each region using analytical conditions for
policy dominance, equivalence, and switching, in
\(O(|\mathcal C||\mathcal J|+|\mathcal C|\log|\mathcal C|)\) time per
decision period.
The numerical results quantify the performance lost relative to
centralized optimization. For a fleet of \(3{,}000\) drivers, Policy
Map attained platform profit within \(4.2\%\) of the Centralized Model while
reducing the computation time from \(864\) to \(0.09\) seconds per decision
period. In the dynamic simulation over \(600\) periods, Policy Map improved
platform profit by \(9.22\%\) and driver profit by \(9.38\%\) on average
relative to JPR and Rebalancing and attained the highest fleet confidence.
These improvements persisted across alternative input distributions and
under estimation errors in the driver-level inputs. Adherence-aware
regional policy selection thus retains most of the value of centralized
optimization while meeting real-time computational requirements.
Several directions remain for future work. First, estimating the driver
responses to recommendations, cashback, and surge from platform data,
for example through field experiments, would calibrate Policy Map to a
specific market. Second, incorporating passenger waiting time into the
regional objective would allow the platform to balance profit and service
quality explicitly. Third, characterizing the dynamics of driver
confidence under a given policy, including the existence, stability, and
convergence of its trajectory, and designing policies that steer the fleet
toward desired adherence levels are natural extensions of this work.

\section*{Acknowledgment}

This work was conducted independently and has not been sponsored, reviewed, or endorsed by Uber. The views, findings, and conclusions
expressed in this paper are solely those of the authors and do not necessarily reflect those of Uber.

\section*{CRediT Authorship Contribution Statement}

\textbf{Avalpreet~Singh~Brar:} Conceptualization, Methodology, Software,
Formal analysis, Investigation, Visualization, Writing~-- original draft.
\textbf{Rong~Su:} Methodology, Supervision, Funding acquisition, Writing~-- review \&
editing.
\textbf{Christos~G.~Cassandras:} Methodology, Writing~-- review \& editing.
\textbf{Max~Ng:} Validation, Writing~-- review \& editing.
\textbf{Yi~Zhang:} Validation, Writing~-- review \& editing.
\textbf{Xinling~Li:} Validation, Writing~-- review \& editing.
\textbf{Yuling~Li:} Validation, Writing~-- review \& editing.
\textbf{Kun~Zhang:} Validation, Writing~-- review \& editing.
\textbf{Gioele~Zardini:} Methodology, Supervision, Writing~-- review \& editing.

%% file: appendix.tex
\emergencystretch=3em
\section{Proofs of the Policy-Ordering Propositions}
\label{app:policy-ordering-proofs}

This appendix derives the regional solutions summarized in
Table~\ref{tab:policy-map} and proves
Propositions~\ref{prop:aacb-aavr-ordering}--\ref{prop:aahm-aacb-ordering}. The
fleet-size thresholds follow by equating expected regional supply with the
corresponding expected demand. As in \cref{sec:scalable-policy-map}, the time index \(k\) is omitted.

\paragraph{Notation} Recall from \eqref{eq:baseline-supply} that
\(S_j^-\) is the baseline supply contributed by drivers outside region
\(j\)'s tagged pool. For a given \(S_j^-\), the thresholds
\(N_j^{BL}\), \(N_j^{VR}\), \(N_j^{CB}\), \(N_j^{HM}\), and \(N_j^{HM,0}\)
below are the pool sizes at which the optimal regime of each policy
changes. Define the residual demand
\(\tilde\lambda_j(z):=\lambda_j(z)-S_j^-\). Each threshold is obtained by equating the
planned pool supply \(N_j\hat\mu_j^\pi(\cdot)\) with the residual demand
\(\tilde\lambda_j(\cdot)\). The planned pool responses \(\hat\mu_j^\pi(\cdot)\) are
those in \eqref{eq:aggregate-response}, so that \(\hat\mu_j^{VR}(1)\),
\(\hat\mu_j^{CB}(1,1)\), and \(\hat\mu_j^{HM}(1,z)\) correspond to
recommending every driver in the pool, with full cashback under AACB and
surge level \(z\) under AAHM. The quantities \(a_j^{\pi\star}\) and \(\rho_j^{\pi\star}\)
denote the expected served demand \eqref{eq:regional-served-demand} and the
planned profit \eqref{eq:regional-policy-profits} of policy \(\pi\) at its
optimal decision.

\subsection{Regional Policy Solutions}

\subsubsection{AAVR}

Under AAVR, expected supply to region \(j\) is
\(S_j^-+N_j\hat\mu_j^{VR}(\hat x_j^{VR})
=S_j^-+N_j(\bar L_j^{BL}+\bar U_j^{VR}\hat x_j^{VR})\). If
\(S_j^-+N_j\bar L_j^{BL}\geq\lambda_j(0)\), i.e.
\(N_j\geq N_j^{BL}:=\tilde\lambda_j(0)/\bar L_j^{BL}\), no recommendation
is required and \(\hat x_j^{VR\star}=0\),
\(a_j^{VR\star}=\lambda_j(0)\), \(\rho_j^{VR\star}=\lambda_j(0)r_j^P\).
For \(N_j<N_j^{BL}\), matching expected supply and demand gives
\(\hat x_j^{VR\star}=(\tilde\lambda_j(0)-N_j\bar L_j^{BL})/(N_j\bar U_j^{VR})\).
The upper bound \(\hat x_j^{VR\star}=1\) is reached at
\(N_j^{VR}:=\tilde\lambda_j(0)/\hat\mu_j^{VR}(1)\), and
\(N_j^{VR}\leq N_j^{BL}\) since \(\hat\mu_j^{VR}(1)\geq\bar L_j^{BL}\).
Hence, for \(N_j^{VR}\leq N_j<N_j^{BL}\), the platform uses partial
recommendation and obtains \(a_j^{VR\star}=\lambda_j(0)\) and
\(\rho_j^{VR\star}=\lambda_j(0)r_j^P\). For \(N_j<N_j^{VR}\), full
recommendation remains supply constrained, so
\(\hat x_j^{VR\star}=1\),
\(a_j^{VR\star}=S_j^-+N_j\hat\mu_j^{VR}(1)\), and
\(\rho_j^{VR\star}=\bigl[S_j^-+N_j\hat\mu_j^{VR}(1)\bigr]r_j^P\).

\subsubsection{AACB}
\label{app:aacb-solution}

Under AACB, expected supply is
\(S_j^-+N_j\bigl(\bar L_j^{BL}
+\bar U_j^{VR}\hat x_j^{CB}
+\bar U_j^{CB}\hat y_j^{CB}\bigr)\).
For \(N_j\geq N_j^{VR}\), recommendation alone already matches supply
and demand, so cashback is unnecessary and AACB coincides with the AAVR
solution: \(\hat y_j^{CB\star}=0\) and \(\hat x_j^{CB\star}\) equal to the
AAVR value on \(N_j^{VR}\leq N_j<N_j^{BL}\) (partial) or \(0\) on
\(N_j\geq N_j^{BL}\) (none), with
\(a_j^{CB\star}=\lambda_j(0)\), \(\rho_j^{CB\star}=\lambda_j(0)r_j^P\) in
either case.

Cashback is activated only if full recommendation leaves a demand gap,
\(\tilde\lambda_j(0)-N_j\hat\mu_j^{VR}(1)>0\), and the expected revenue
from the uplift of a cashback recipient exceeds its expected cashback cost,
that is, \(r_j^P\bar U_j^{CB}>\bar\kappa_j^{CB}\);
otherwise, AACB adopts the AAVR decision and
\(\rho_j^{CB\star}=\rho_j^{VR\star}\).

Suppose now that the activation condition holds, so that
\(N_j<N_j^{VR}\) and full recommendation alone is insufficient. Matching expected supply and demand with \(\hat x_j^{CB}=1\)
gives
\(\hat y_j^{CB\star}=(\tilde\lambda_j(0)-N_j\hat\mu_j^{VR}(1))/(N_j\bar U_j^{CB})\).
The upper bound \(\hat y_j^{CB\star}=1\) is reached at
\(N_j^{CB}:=\tilde\lambda_j(0)/\hat\mu_j^{CB}(1,1)\), and
\(N_j^{CB}\leq N_j^{VR}\) since \(\hat\mu_j^{CB}(1,1)\geq\hat\mu_j^{VR}(1)\).
For \(N_j^{CB}\leq N_j<N_j^{VR}\), the AACB solution uses full
recommendation and partial cashback, with \(a_j^{CB\star}=\lambda_j(0)\)
and
\(\rho_j^{CB\star}=\lambda_j(0)r_j^P-N_j\hat y_j^{CB\star}\bar\kappa_j^{CB}\).
For \(N_j<N_j^{CB}\), even full recommendation and full cashback remain
supply constrained:
\(\hat x_j^{CB\star}=\hat y_j^{CB\star}=1\),
\(a_j^{CB\star}=S_j^-+N_j\hat\mu_j^{CB}(1,1)\), and
\(\rho_j^{CB\star}=\bigl[S_j^-+N_j\hat\mu_j^{CB}(1,1)\bigr]r_j^P-N_j\bar\kappa_j^{CB}\).

\subsubsection{AAHM}
\label{app:aahm-solution}

Under AAHM, expected supply is
\(S_j^-+N_j\bigl[\bar L_j^{BL}+\bar U_j^{HM}(z)\hat x_j^{HM}\bigr]\).
The surge level \(z_{s,j}\) in \eqref{eq:optimal-surge} maximizes the
revenue \(r_j^P[1+z]\lambda_j(z)\) when the planned supply is at least the
expected demand. If the pool is sufficiently large, that is,
\(N_j\geq N_j^{HM}\) with \(N_j^{HM}\) defined below, AAHM uses
\(z_{s,j}\); otherwise, it raises the surge to the equilibrium level at
which the planned supply under full recommendation equals the expected
demand.

At \(z_{s,j}\), no recommendation is required whenever
\(S_j^-+N_j\bar L_j^{BL}\geq\lambda_j(z_{s,j})\), i.e.\
\(N_j\geq N_j^{HM,0}:=\tilde\lambda_j(z_{s,j})/\bar L_j^{BL}\)
(equivalently \(\hat\mu_j^{HM}(0,z_{s,j})\), since
\(\hat\mu_j^{HM}(0,z):=\bar L_j^{BL}\) for every \(z\)). For
\(N_j\geq N_j^{HM,0}\),
\(\hat x_j^{HM\star}=0\), \(z_j^{HM\star}=z_{s,j}\),
\(a_j^{HM\star}=\lambda_j(z_{s,j})\),
\(\rho_j^{HM\star}=\lambda_j(z_{s,j})r_j^P[1+z_{s,j}]\).

For \(N_j<N_j^{HM,0}\), matching supply and demand at \(z_{s,j}\) gives
\(\hat x_j^{HM\star}=(\tilde\lambda_j(z_{s,j})-N_j\bar L_j^{BL})/(N_j\bar U_j^{HM}(z_{s,j}))\).
The upper bound \(\hat x_j^{HM\star}=1\) is attained at
\(N_j^{HM}:=\tilde\lambda_j(z_{s,j})/\hat\mu_j^{HM}(1,z_{s,j})\), and
\(N_j^{HM}\leq N_j^{HM,0}\) since \(\hat\mu_j^{HM}(1,z_{s,j})\geq\bar L_j^{BL}\).
For \(N_j^{HM}\leq N_j<N_j^{HM,0}\), AAHM uses partial recommendation at
\(z_{s,j}\), yielding \(a_j^{HM\star}=\lambda_j(z_{s,j})\),
\(\rho_j^{HM\star}=\lambda_j(z_{s,j})r_j^P[1+z_{s,j}]\).

For \(N_j<N_j^{HM}\), even full recommendation is supply constrained at
\(z_{s,j}\): \(S_j^-+N_j\hat\mu_j^{HM}(1,z_{s,j})<\lambda_j(z_{s,j})\).
By \cref{def:policy-response-ordering,asm:surge-demand},
\(\hat\mu_j^{HM}(1,z)\) is nondecreasing and continuous in \(z\) and
\(\lambda_j(z)\) is nonincreasing and continuous, so the supply gap
\(S_j^-+N_j\hat\mu_j^{HM}(1,z)-\lambda_j(z)\) is nondecreasing and
continuous in \(z\). The gap is negative at \(z_{s,j}\) and nonnegative at
\(\bar z_j\), where \(\lambda_j(\bar z_j)=0\); hence its smallest zero
\(z_{e,j}(N_j)\) exists and satisfies \(z_{e,j}(N_j)>z_{s,j}\) and
\(S_j^-+N_j\hat\mu_j^{HM}(1,z_{e,j}(N_j))=\lambda_j(z_{e,j}(N_j))\).
For \(0\leq z<z_{e,j}(N_j)\) the system is supply constrained and its
full-recommendation profit
\(\bigl[S_j^-+N_j\hat\mu_j^{HM}(1,z)\bigr]r_j^P[1+z]\) increases with
\(z\); for \(z\geq z_{e,j}(N_j)>z_{s,j}\) it is demand constrained and its
profit \(\lambda_j(z)r_j^P[1+z]\) is nonincreasing beyond \(z_{s,j}\).
Hence profit is maximized at the crossing:
\(\hat x_j^{HM\star}=1\), \(z_j^{HM\star}=z_{e,j}(N_j)\),
\(a_j^{HM\star}=S_j^-+N_j\hat\mu_j^{HM}\bigl(1,z_{e,j}(N_j)\bigr)=\lambda_j\bigl(z_{e,j}(N_j)\bigr)\), and
\(\rho_j^{HM\star}=a_j^{HM\star}r_j^P\bigl[1+z_{e,j}(N_j)\bigr]\).

\begin{table}[tbh]
\centering
\resizebox{\textwidth}{!}{%
\begin{tikzpicture}[
    x=0.75cm,
    y=0.75cm,
    regime/.style={
        draw=gray!55,
        fill=gray!7,
        rounded corners=3pt,
        line width=0.45pt,
        inner sep=4pt,
        align=left,
        font=\scriptsize
    },
    policytitle/.style={
        anchor=south,
        font=\bfseries\small,
        fill=gray!12,
        draw=gray!40,
        rounded corners=2pt,
        line width=0.3pt,
        inner xsep=7pt,
        inner ysep=2pt
    },
    axisline/.style={
        draw=gray!70,
        line width=0.55pt,
        -{Stealth[length=4pt,width=3pt]}
    },
    threshold/.style={
        draw=black!80,
        line width=0.9pt
    }
]


\def\ytop{0}
\def\ybottom{-22}

\def\xVR{0}
\def\xCB{10}
\def\xHM{22}

\def\xVRlabel{0.45}
\def\xCBlabel{10.45}
\def\xHMlabel{22.45}

\def\xVRbox{5}
\def\xCBbox{16.0}
\def\xHMbox{27.2}


\def\ySharedOne{-13.6}
\def\ySharedZero{-18.0}

\def\yCBfull{-5.6}

\def\yHMone{-8.0}
\def\yHMzero{-16.0}


\node[policytitle]
at (\xVR,0.65)
{AAVR};

\node[
    anchor=east,
    font=\scriptsize
]
at (\xVR-0.20,\ytop)
{$N_j=0$};

\draw[axisline]
(\xVR,\ytop) -- (\xVR,\ybottom);

\node[
    anchor=north,
    font=\scriptsize
]
at (\xVR,\ybottom-0.30)
{increasing $N_j$};

\draw[threshold]
(\xVR-0.13,\ySharedOne) --
(\xVR+0.13,\ySharedOne);

\node[
    anchor=west,
    font=\scriptsize
]
at (\xVRlabel,\ySharedOne)
{$\displaystyle
N_j^{VR}=\frac{\tilde\lambda_j(0)}
{\hat\mu_j^{VR}(1)}
$};

\draw[threshold]
(\xVR-0.13,\ySharedZero) --
(\xVR+0.13,\ySharedZero);

\node[
    anchor=west,
    font=\scriptsize
]
at (\xVRlabel,\ySharedZero)
{$\displaystyle
N_j^{BL}=\frac{\tilde\lambda_j(0)}
{\bar L_j^{BL}}
$};

\node[
    regime,
    anchor=center,
    text width=6.4cm
]
at (\xVRbox,-11.4)
{
{\bfseries Full recommendation}\\[3pt]
$\hat x_j^{VR\star}=1$\\[2pt]
$a_j^{VR\star}=S_j^-+N_j\hat\mu_j^{VR}(1)$\\[2pt]
$\rho_j^{VR\star}=\bigl[S_j^-+N_j\hat\mu_j^{VR}(1)\bigr]r_j^P$
};

\node[
    regime,
    anchor=center,
    text width=6.4cm
]
at (\xVRbox,-15.8)
{
{\bfseries Partial recommendation}\\[3pt]
$\displaystyle
\hat x_j^{VR\star}
=
\frac{
\tilde\lambda_j(0)-N_j\bar L_j^{BL}
}{
\bar U_j^{VR}N_j
}$\\[4pt]
$a_j^{VR\star}=\lambda_j(0),\qquad
\rho_j^{VR\star}=\lambda_j(0)r_j^P$
};

\node[
    regime,
    anchor=center,
    text width=6.4cm
]
at (\xVRbox,-20.0)
{
{\bfseries No recommendation}\\[3pt]
$\hat x_j^{VR\star}=0$\\[2pt]
$a_j^{VR\star}=\lambda_j(0),\qquad
\rho_j^{VR\star}=\lambda_j(0)r_j^P$
};


\node[policytitle]
at (\xCB,0.65)
{AACB};

\node[
    anchor=east,
    font=\scriptsize
]
at (\xCB-0.20,\ytop)
{$N_j=0$};

\draw[axisline]
(\xCB,\ytop) -- (\xCB,\ybottom);

\node[
    anchor=north,
    font=\scriptsize
]
at (\xCB,\ybottom-0.30)
{increasing $N_j$};

\draw[threshold]
(\xCB-0.13,\yCBfull) --
(\xCB+0.13,\yCBfull);

\node[
    anchor=west,
    font=\scriptsize
]
at (\xCBlabel,\yCBfull)
{$\displaystyle
N_j^{CB}=\frac{\tilde\lambda_j(0)}
{\hat\mu_j^{CB}(1,1)}
$};

\draw[threshold]
(\xCB-0.13,\ySharedOne) --
(\xCB+0.13,\ySharedOne);

\node[
    anchor=west,
    font=\scriptsize
]
at (\xCBlabel,\ySharedOne)
{$\displaystyle
N_j^{VR}=\frac{\tilde\lambda_j(0)}
{\hat\mu_j^{VR}(1)}
$};

\draw[threshold]
(\xCB-0.13,\ySharedZero) --
(\xCB+0.13,\ySharedZero);

\node[
    anchor=west,
    font=\scriptsize
]
at (\xCBlabel,\ySharedZero)
{$\displaystyle
N_j^{BL}=\frac{\tilde\lambda_j(0)}
{\bar L_j^{BL}}
$};

\node[
    regime,
    anchor=center,
    text width=7.2cm
]
at (\xCBbox,-2.8)
{
{\bfseries Full recommendation + Full cashback}\\[3pt]
$\hat x_j^{CB\star}=1,\qquad
\hat y_j^{CB\star}=1$\\[2pt]
$a_j^{CB\star}=S_j^-+N_j\hat\mu_j^{CB}(1,1)$\\[2pt]
$\rho_j^{CB\star}
=
\bigl[S_j^-+N_j\hat\mu_j^{CB}(1,1)\bigr]r_j^P
-
N_j\bar\kappa_j^{CB}$
};

\node[
    regime,
    anchor=center,
    text width=7.2cm
]
at (\xCBbox,-9.4)
{
{\bfseries Full recommendation + Partial cashback}\\[3pt]
$\displaystyle
\hat x_j^{CB\star}=1,\qquad
\hat y_j^{CB\star}
=
\frac{
\tilde\lambda_j(0)-N_j\hat\mu_j^{VR}(1)
}{
\bar U_j^{CB}N_j
}$\\[4pt]
$a_j^{CB\star}=\lambda_j(0)$\\[2pt]
$\rho_j^{CB\star}
=
\lambda_j(0)r_j^P
-
N_j\hat y_j^{CB\star}\bar\kappa_j^{CB}$
};

\node[
    regime,
    anchor=center,
    text width=7.2cm
]
at (\xCBbox,-15.8)
{
{\bfseries Partial recommendation (= AAVR)}\\[3pt]
$\displaystyle
\hat x_j^{CB\star}
=
\frac{
\tilde\lambda_j(0)-N_j\bar L_j^{BL}
}{
\bar U_j^{VR}N_j
},
\qquad
\hat y_j^{CB\star}=0$\\[4pt]
$a_j^{CB\star}=\lambda_j(0),\qquad
\rho_j^{CB\star}=\lambda_j(0)r_j^P$
};

\node[
    regime,
    anchor=center,
    text width=7.2cm
]
at (\xCBbox,-20.1)
{
{\bfseries No recommendation}\\[3pt]
$\hat x_j^{CB\star}=0,\qquad
\hat y_j^{CB\star}=0$\\[2pt]
$a_j^{CB\star}=\lambda_j(0),\qquad
\rho_j^{CB\star}=\lambda_j(0)r_j^P$
};


\node[policytitle]
at (\xHM,0.65)
{AAHM};

\node[
    anchor=east,
    font=\scriptsize
]
at (\xHM-0.20,\ytop)
{$N_j=0$};

\draw[axisline]
(\xHM,\ytop) -- (\xHM,\ybottom);

\node[
    anchor=north,
    font=\scriptsize
]
at (\xHM,\ybottom-0.30)
{increasing $N_j$};

\draw[threshold]
(\xHM-0.13,\yHMone) --
(\xHM+0.13,\yHMone);

\node[
    anchor=west,
    font=\scriptsize
]
at (\xHMlabel,\yHMone)
{$\displaystyle
N_j^{HM}=\frac{
\tilde\lambda_j(z_{s,j})
}{
\hat\mu_j^{HM}(1,z_{s,j})
}
$};

\draw[threshold]
(\xHM-0.13,\yHMzero) --
(\xHM+0.13,\yHMzero);

\node[
    anchor=west,
    font=\scriptsize
]
at (\xHMlabel,\yHMzero)
{$\displaystyle
N_j^{HM,0}=\frac{
\tilde\lambda_j(z_{s,j})
}{
\hat\mu_j^{HM}(0,z_{s,j})
}
$};

\node[
    regime,
    anchor=center,
    text width=7.2cm
]
at (\xHMbox,-3.7)
{
{\bfseries Full recommendation + Equilibrium surge}\\[3pt]
$\hat x_j^{HM\star}=1,\qquad
z_j^{HM\star}=z_{e,j}(N_j)$\\[2pt]
$a_j^{HM\star}
=
S_j^-+N_j\hat\mu_j^{HM}\bigl(1,z_{e,j}(N_j)\bigr)$\\[2pt]
$\rho_j^{HM\star}
=
a_j^{HM\star}\,r_j^P\bigl[1+z_{e,j}(N_j)\bigr]$
};

\node[
    regime,
    anchor=center,
    text width=7.2cm
]
at (\xHMbox,-12.0)
{
{\bfseries Partial recommendation + Optimal surge}\\[3pt]
$\displaystyle
\hat x_j^{HM\star}
=
\frac{
\tilde\lambda_j(z_{s,j})
-
N_j\hat\mu_j^{HM}(0,z_{s,j})
}{
\bar U_j^{HM}(z_{s,j})N_j
},
\quad
z_j^{HM\star}=z_{s,j}$\\[4pt]
$a_j^{HM\star}=\lambda_j(z_{s,j})$\\[2pt]
$\rho_j^{HM\star}
=
\lambda_j(z_{s,j})r_j^P[1+z_{s,j}]$
};

\node[
    regime,
    anchor=center,
    text width=7.2cm
]
at (\xHMbox,-20.0)
{
{\bfseries No recommendation + Optimal surge}\\[3pt]
$\hat x_j^{HM\star}=0,\qquad
z_j^{HM\star}=z_{s,j}$\\[2pt]
$a_j^{HM\star}=\lambda_j(z_{s,j})$\\[2pt]
$\rho_j^{HM\star}
=
\lambda_j(z_{s,j})r_j^P[1+z_{s,j}]$
};

\end{tikzpicture}%
}

\caption{Closed-form regional policy map for AAVR, AACB, and AAHM as a
function of the pool size \(N_j\) for a given baseline supply \(S_j^-\) from
drivers outside the pool.
Each vertical axis is read top to bottom, with \(N_j=0\) at the top. The boxes between
consecutive thresholds report the optimal intervention, the resulting
expected served demand \(a_j^{\pi\star}\), and platform profit
\(\rho_j^{\pi\star}\). The AACB cashback regimes apply when
\(r_j^P\bar U_j^{CB}>\bar\kappa_j^{CB}\); otherwise AACB adopts the AAVR
decision.}
\label{tab:policy-map}
\end{table}

\subsection{Proof of Proposition~\ref{prop:aacb-aavr-ordering}}
\label{app:proof-aacb-aavr}

\begin{proof}
Setting \(\hat y_j^{CB}=0\) reproduces the AAVR decision, so
\(\rho_j^{CB\star}\geq\rho_j^{VR\star}\). If
\(\tilde\lambda_j(0)-N_j\hat\mu_j^{VR}(1)\leq0\), full recommendation
already meets demand, so cashback adds cost but no served demand, and
\(\rho_j^{CB\star}=\rho_j^{VR\star}\).

Otherwise, when \(N_j<N_j^{VR}\), full recommendation leaves a supply
shortage, \(\tilde\lambda_j(0)-N_j\hat\mu_j^{VR}(1)>0\), and
\(\rho_j^{VR\star}=[S_j^-+N_j\hat\mu_j^{VR}(1)]r_j^P\). The cashback
decisions yield
\(\rho_j^{CB\star}=\lambda_j(0)r_j^P-N_j\hat y_j^{CB\star}\bar\kappa_j^{CB}\)
with \(N_j\hat y_j^{CB\star}=(\tilde\lambda_j(0)-N_j\hat\mu_j^{VR}(1))/\bar U_j^{CB}\) for
\(N_j^{CB}\leq N_j<N_j^{VR}\), and
\(\rho_j^{CB\star}=[S_j^-+N_j\hat\mu_j^{CB}(1,1)]r_j^P-N_j\bar\kappa_j^{CB}\)
with \(\hat\mu_j^{CB}(1,1)=\hat\mu_j^{VR}(1)+\bar U_j^{CB}\) for
\(N_j<N_j^{CB}\), so that
\[
\rho_j^{CB\star}-\rho_j^{VR\star}
=
\begin{cases}
\bigl(\tilde\lambda_j(0)-N_j\hat\mu_j^{VR}(1)\bigr)
\left(r_j^P-\dfrac{\bar\kappa_j^{CB}}{\bar U_j^{CB}}\right),
& N_j^{CB}\leq N_j<N_j^{VR},\\[8pt]
N_j\bigl(r_j^P\bar U_j^{CB}-\bar\kappa_j^{CB}\bigr),
& N_j<N_j^{CB}.
\end{cases}
\]
In both cases, the difference is positive if and only if the cashback
activation condition \(r_j^P\bar U_j^{CB}>\bar\kappa_j^{CB}\)
holds, in which case AACB recommends region \(j\)
to every driver and offers cashback to the fraction \(\hat y_j^{CB\star}\);
otherwise, AACB adopts the AAVR decision. Hence
\(\rho_j^{CB\star}>\rho_j^{VR\star}\) if and only if
\eqref{eq:aacb-aavr-ordering} holds.
\end{proof}

\subsection{Proof of Proposition~\ref{prop:aahm-aavr-ordering}}
\label{app:proof-aahm-aavr}

\begin{proof}
Setting \(z_j^{HM}=0\) reproduces the AAVR decision because
\(L_{cj}^{HM}(1,0)=L_{cj}^{VR}(1)\) by \cref{def:policy-response-ordering},
so \(\rho_j^{HM\star}\geq\rho_j^{VR\star}\).
For the equality condition, consider first \(z_{s,j}=0\). Then \(\hat\mu_j^{HM}(1,0)=\hat\mu_j^{VR}(1)\), so the
AAHM thresholds in Table~\ref{tab:policy-map} reduce to the AAVR
thresholds, \(N_j^{HM}=N_j^{VR}\) and \(N_j^{HM,0}=N_j^{BL}\), and
\(S_j^-+N_j\hat\mu_j^{VR}(1)\geq\lambda_j(0)\) is equivalent to
\(N_j\geq N_j^{VR}\). For \(N_j\geq N_j^{VR}\), both policies meet the expected demand at zero
surge, and
\(\rho_j^{HM\star}=r_j^P[1+z_{s,j}]\lambda_j(z_{s,j})=r_j^P\lambda_j(0)=\rho_j^{VR\star}\).
For \(N_j<N_j^{VR}\), AAHM uses the balancing surge
\(z_{e,j}(N_j)>0\) of \ref{app:aahm-solution}, and since
\(\rho_j^{VR\star}\leq r_j^P[S_j^-+N_j\hat\mu_j^{VR}(1)]\) and
\(\hat\mu_j^{HM}(1,z)\) is nondecreasing in \(z\),
\(\rho_j^{HM\star}=r_j^P[1+z_{e,j}(N_j)][S_j^-+N_j\hat\mu_j^{HM}(1,z_{e,j}(N_j))]>r_j^P[S_j^-+N_j\hat\mu_j^{VR}(1)]\geq\rho_j^{VR\star}\).
It remains to show that equality fails when \(z_{s,j}>0\), in which case \([1+z_{s,j}]\lambda_j(z_{s,j})>\lambda_j(0)\)
because \(z_{s,j}\) is the smallest maximizer in \eqref{eq:optimal-surge}.
For \(N_j\geq N_j^{HM}\),
\(\rho_j^{HM\star}=r_j^P[1+z_{s,j}]\lambda_j(z_{s,j})>r_j^P\lambda_j(0)\geq\rho_j^{VR\star}\),
and for \(N_j<N_j^{HM}\), AAHM uses the balancing surge
\(z_{e,j}(N_j)>z_{s,j}\), and the argument above gives
\(\rho_j^{HM\star}>\rho_j^{VR\star}\).
\end{proof}

\subsection{Proof of Proposition~\ref{prop:aahm-aacb-ordering}}
\label{app:proof-aahm-aacb}

\begin{proof}
Since \eqref{eq:aacb-aavr-ordering} holds,
\(r_j^P\bar U_j^{CB}>\bar\kappa_j^{CB}\geq0\), so \(\bar U_j^{CB}>0\). By \ref{app:aahm-solution}, AAHM serves the full
expected demand at \(z_j^{HM\star}\) in each case, so
\(\rho_j^{HM\star}=r_j^P[1+z_j^{HM\star}]\lambda_j(z_j^{HM\star})\). By
\cref{prop:aacb-aavr-ordering}, AACB uses full recommendation and the
cashback fraction \(\hat y_j^{CB\star}\). Since
\(\hat\mu_j^{CB}(1,1)=\hat\mu_j^{VR}(1)+\bar U_j^{CB}\), \(\hat y_j^{CB\star}=1\)
if and only if \(S_j^-+N_j\hat\mu_j^{CB}(1,1)\leq\lambda_j(0)\), in which case
AACB serves \(S_j^-+N_j\hat\mu_j^{CB}(1,1)\) and
\(\rho_j^{CB\star}=r_j^P\bigl[S_j^-+N_j\hat\mu_j^{CB}(1,1)\bigr]-N_j\bar\kappa_j^{CB}\);
otherwise, AACB meets demand and
\(\rho_j^{CB\star}=r_j^P\lambda_j(0)-(\bar\kappa_j^{CB}/\bar U_j^{CB})
\bigl[\lambda_j(0)-S_j^--N_j\hat\mu_j^{VR}(1)\bigr]\). Dividing
\(\rho_j^{HM\star}>\rho_j^{CB\star}\) by \(r_j^P>0\) gives
\eqref{eq:aahm-aacb-ordering}.
\end{proof}

\section{Calibration of the Policy Map Parameters}
\label{app:calibration}

The baseline-supply discount \(\eta_S\) and the proximity exponent
\(\theta\) are selected on \(50\) high-demand periods that are separate from those of
Case Studies I, III, and IV, each with an
independently drawn driver population of \(3{,}000\) drivers with confidence drawn from Uniform\([0,1]\) and the demand and driver behavior of
\cref{sec:sim-setup}. \Cref{tab:calibration} reports the mean
platform profit of Policy Map over these periods for each pair on the grid.
The pair \(\eta_S=0.75\) and \(\theta=0.1\) attains the highest mean and is
used in all case studies. The platform profit varies by at most \(0.2\%\)
across \(\theta\) for \(\eta_S=0.75\), whereas it varies by up to \(2.2\%\)
across \(\eta_S\) for each \(\theta\).

\begin{table}[htbp]
  \centering
  \caption{Mean platform profit (\$) of Policy Map over the \(50\) calibration
  periods for each pair of the baseline-supply discount \(\eta_S\) and the
  proximity exponent \(\theta\). The maximum is shown in bold.}
  \label{tab:calibration}
  \scriptsize
  \begin{tabular}{lrrrr}
    \toprule
    & \(\theta=0.1\) & \(\theta=0.3\) & \(\theta=0.5\) & \(\theta=1\) \\
    \midrule
    \(\eta_S=0\)    & 5873.12 & 5874.37 & 5864.40 & 5856.20 \\
    \(\eta_S=0.25\) & 5939.34 & 5931.69 & 5948.54 & 5931.19 \\
    \(\eta_S=0.5\)  & 5994.67 & 5999.51 & 5987.90 & 5978.12 \\
    \(\eta_S=0.75\) & \textbf{6000.57} & 5990.08 & 5996.99 & 5987.13 \\
    \(\eta_S=1\)    & 5928.62 & 5932.34 & 5928.41 & 5921.67 \\
    \bottomrule
  \end{tabular}
\end{table}

\section{Additional Results of Case Study III}
\label{app:case2-distributions}

\begin{figure}[H]
  \centering
  \includegraphics[width=\linewidth,height=0.49\textheight,keepaspectratio]{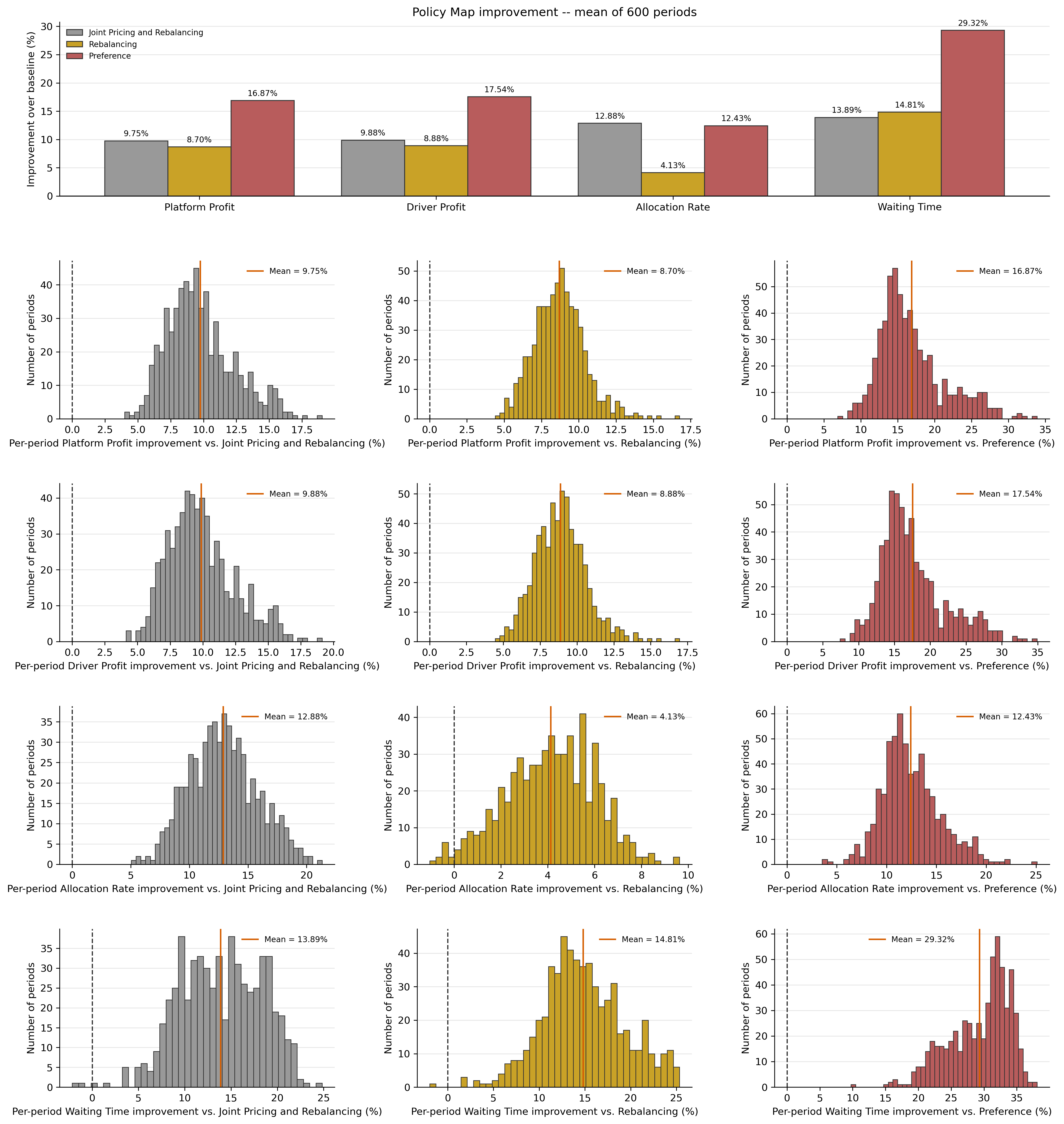}
  \caption{Top: Policy Map's mean \% improvement over each baseline (JPR,
  Rebalancing, Preference) on Platform Profit, Driver Profit, Allocation
  Rate, and Waiting Time, mean over $600$ periods. Bottom four rows: the
  full per-period distribution of that \% improvement underlying each
  top-row bar, one histogram per metric-baseline pair, with the dashed
  line at zero and the solid line at the distribution's mean.}
  \label{fig:case2-improvement-distributions}
\end{figure}